\documentclass{article}
\usepackage[margin=1.25in]{geometry}
\usepackage{amsmath, amssymb, amsthm, mathtools,amscd,mathalpha,amsfonts,mathrsfs,tikz-cd}

\usepackage{listings}
\usepackage{enumerate}
\usepackage[parfill]{parskip}
\usepackage{xcolor}
\usepackage{appendix}
\usepackage{graphicx}
\usepackage[font={it}]{caption}
\usepackage{subcaption}
\usepackage{float}
\usepackage[hidelinks]{hyperref}
\usepackage{mathabx}
\usepackage[
backend=biber,
style=alphabetic,
sorting=nyt
]{biblatex}
\newtheorem{theorem}{Theorem}[section]

\newtheorem{corollary}[theorem]{Corollary}
\newtheorem{prop}[theorem]{Proposition}
\newtheorem{lemma}[theorem]{Lemma}

\newtheorem*{lemma*}{Lemma}
\newtheorem{remark}[theorem]{Remark}
\newtheorem{definition}[theorem]{Definition}
\newtheorem{thmalpha}{Theorem}

\usetikzlibrary{arrows.meta}

\newcommand{\olP}{\overline{P}}
\newcommand{\olQ}{\overline{Q}}
\newcommand{\olR}{\overline{R}}

\DeclareMathOperator\Z{\mathbb{Z}}
\DeclareMathOperator\R{\mathbb{R}}
\DeclareMathOperator\C{\mathbb{C}}
\DeclareMathOperator\F{\mathbb{F}}
\DeclareMathOperator\tr{tr}

\DeclareMathOperator\spec{spec}

\DeclareMathOperator\gap{gap}
\DeclareMathOperator\HGP{HGP}
\DeclareMathOperator\Bohr{Bohr}
\DeclarePairedDelimiter{\angles}{\langle}{\rangle}

\DeclareMathOperator\cA{\mathcal{A}}
\DeclareMathOperator\cB{\mathcal{B}}
\DeclareMathOperator\cH{\mathcal{H}}
\DeclareMathOperator\cL{\mathcal{L}}
\DeclareMathOperator\cS{\mathcal{S}}

\usepackage{physics}

\usepackage[normalem]{ulem}

\title{Classical comparison theorem for Davies Lindbladians of qLDPC codes}
\author{Adam Artymowicz$^{1,2}$\\[1.5ex]
    \parbox{0.9\textwidth}{\centering\small
    $^1$Joint Center for Quantum Information and Computer Science,\\ NIST/University of Maryland, College Park, MD 20742, USA\\[0.5ex]
    $^2$Joint Quantum Institute,\\ NIST/University of Maryland, College Park, MD 20742, USA}}
\date{December 23, 2026}

\begin{document}

\maketitle

\begin{abstract}
We study the Davies generator $\cL_q$ of a quantum low-density parity-check (qLDPC) stabilizer code coupled to a thermal bath through single-qubit Pauli operators. We define a classical Markov chain with generator $\cL_c$ and show that the spectra of $-\cL_c$ and $-\cL_q$ agree (with multiplicities) below a system-size-independent constant $c_\beta>0$. The classical Markov chain takes the form of Glauber dynamics on a spin system which inherits its locality properties from the quantum code. This comparison reduces questions such as the presence or absence of self-correction and the convergence of dissipative Gibbs samplers to analogous questions about the classical system. We illustrate the correspondence with several immediate applications, including fast-mixing of qLDPC codes at high temperature and a lower bound on the Davies gap of hypergraph product codes by the gaps of their classical factors.
\end{abstract}

\section{Introduction}
Stabilizer codes \cite{Gottesman1997} are ubiquitous in the fields of both quantum information theory and condensed matter physics. In quantum information, they are the standard paradigm of quantum error correction. In condensed matter physics their Hamiltonians are prototypical models of topologically ordered phases of matter \cite{Kitaev2003,Brown2016}. The interpretation of stabilizer codes as Hamiltonians of physical systems is due to Kitaev, who introduced the first example of this correspondence in the toric code and its generalizations \cite{Kitaev2003}. By assigning an energetic penalty to error syndromes, Kitaev envisioned a phase of matter that corrects errors ``at the physical level'', in analogy with the role of ferromagnetic ordering in classical memories.

It is not clear however that simply assigning an energy penalty to error syndromes is enough to enforce error-correction. The question of whether a given code is indeed \emph{self-correcting} in this sense is a dynamical question about the system coupled to a thermal environment. The standard model of the environment in this context is the Davies generator \cite{Davies1974}, obtained from a weak-coupling limit, and its spectral gap controls the relaxation time of the system.

The 2D toric code was the first stabilizer code where the question of self-correction was studied. There, self-correction fails: the Davies gap is bounded below uniformly in the system size \cite{AlickiFannesHorodecki2009}, so the memory is lost in a time independent of the system size. The 3D toric code fails despite a shrinking gap, while the 4D toric code self-corrects at sufficiently low temperatures \cite{Dennis2002,AlickiHorodecki4D2010}. Many other stabilizer codes have since been analyzed. Haah introduced a family of cubic codes which exhibit partial self-correction \cite{Haah2011,BravyiHaah2013}. Balasubramanian, Davydova and Lin recently constructed a geometrically local 3D CSS stabilizer Hamiltonian that, below a critical temperature, stores a qubit for a time exponential in a power of the system size \cite{BalasubramanianDavydovaLin2026}. Hypergraph products of suitable classical expander codes, which are not geometrically local, retain information for times $e^{\Omega(\sqrt{n})}$ at sufficiently low temperature \cite{Hong2025,Placke2024}.

Many of the above arguments share a common structure. One studies a classical stochastic process on errors or syndromes and transfers what one learns to the quantum dynamics, often by an argument specific to the code at hand. The purpose of this paper is to make that transfer exact and general for qLDPC codes. We associate to each stabilizer code a classical spin system of $2n$ spins, where $n$ is the number of qubits of the stabilizer code. The spin configurations of the classical system are naturally interpreted in terms of Pauli errors, and we assign a spin configuration the energy equal to twice the number of stabilizer generators violated by a given Pauli error. We then endow the classical system with its natural open-system dynamics (spin-flip Glauber dynamics). The main contribution of this work will be a comparison between the classical and quantum dynamics.

We begin with the elementary observation that both the classical and quantum dynamics commute with the action of the stabilizer group $S$. As a result, both classical and quantum dynamics are block-diagonal with respect to a decomposition of their algebra into charged and uncharged sectors. Our first main result (Theorem~\ref{thm:iso-on-S-invariants}) is an explicit intertwiner $\psi$ between the classical and quantum dynamics on the $S$-invariant sectors. The second main result (Theorem~\ref{thm:dephasing}) shows that, for a qLDPC code, both the Davies generator and the classical Glauber dynamics are gapped on the charged sector, with a gap $c_\beta$ that does not depend on the system size. In the quantum system this is an instance of decoherence in the sense of \cite{Zurek2003,Schlosshauer2007}. As a corollary, the spectra of $-\cL_q$ and $-\cL_c$ agree, with multiplicities, on the interval $[0,c_\beta)$ (Corollary~\ref{cor:spectra}), and the corresponding slow modes are related by the explicit intertwiner $\psi$. This identifies the long-time dynamics of the classical and quantum codes. In particular, the question of whether the quantum code is self-correcting, as well as the convergence properties of the Davies generator as a Gibbs sampler \cite{KastoryanoBrandao2016,Gamarnik2024,RouzeFrancaAlhambra2026,Rakovszky2025,Bergamaschi2026}, can be read off from the classical dynamics.

We illustrate the utility of this correspondence with a few immediate applications. First, we show that the Davies generator of every qLDPC code is uniformly gapped above a temperature that depends only on its qLDPC parameters $\ell,w$ (Corollary~\ref{cor:hi-temp}).
Next, we consider hypergraph product codes (HGPs) \cite{TillichZemor2014}. We show that if $H_1,H_2$ are parity-check matrices of full row rank, the Davies gap of their hypergraph product is at least $\min\{c_\beta,\gap(-\cL_{H_1}),\gap(-\cL_{H_2})\}$, where $\cL_{H_i}$ is the Glauber dynamics of the classical code.  Finally, we discuss the implications for toric codes in various spatial dimensions.

\paragraph{Organization.} Section~\ref{sec:setup-setup} recalls the Davies Lindbladian and defines the classical dynamics that we consider. Section~\ref{sec:main-results} states Theorems~\ref{thm:iso-on-S-invariants} and~\ref{thm:dephasing} and derives their consequences for spectra and gaps. We discuss applications in Section~\ref{sec:applications} and compare our results with previous work in Section~\ref{sec:comparison}. Sections~\ref{sec:iso-on-invariants} and~\ref{sec:charged-sector-gaps} contain the proofs of Theorems~\ref{thm:iso-on-S-invariants} and~\ref{thm:dephasing}, respectively. Appendix~\ref{sec:app-proofs} contains the proofs of the applications. Appendix~\ref{sec:glauber-c-star} gives the unified description of the Davies and Glauber generators used in Section~\ref{sec:iso-on-invariants}. Appendix~\ref{sec:gns-dirichlet-proof} proves the Dirichlet-form identity of Lemma~\ref{lem:gns-dirichlet}.

\section{Setup and main results}\label{sec:setup}
\subsection{Setup}\label{sec:setup-setup}
We begin by setting some notation. Let $\cH$ be the Hilbert space of an $n$-qubit system, and write $\cA_q:=\cB(\cH)$ for the algebra of all linear operators on $\cH$. Let $\mathcal{P}_n$ denote the Pauli group on $n$ qubits. Let $g_1,\hdots, g_m$ be elements of $\mathcal{P}_n$ and let $S := \angles{g_1,\hdots, g_m}$ be the subgroup of $\mathcal{P}_n$ they generate. Recall that $g_1,\hdots,g_m$ define a \emph{stabilizer code} if $-1\notin S$, in which case $g_1,...,g_m$ are automatically Hermitian and mutually commuting. The Hamiltonian of the stabilizer code is $H := -\sum_{i=1}^m g_i$. Its eigenvalues lie in $-m+2\Z$, so distinct eigenvalues differ by at least $2$. We endow $\cA_q$ with the GNS inner product $\langle A, B\rangle := \tr(\rho A^\dagger B)$, where $\rho = e^{-\beta H}/Z$ is the Gibbs state of $H$ at inverse temperature $\beta>0$. A stabilizer code with generators $g_1,\hdots,g_m$ is a \emph{qLDPC} code with constants $\ell,w$ if every generator has Pauli weight at most $w$, and every qubit lies in the support of at most $\ell$ of the generators.

\paragraph{Quantum dynamics.} We model the open-system dynamics of the quantum system by the Davies generator, written in the Heisenberg picture.
Let $\{\Pi_E\}_{E \in \spec{H}}$ be the spectral projections of $H$. For an operator $P$ and $\omega\in\R$ let
\begin{align}
    P(\omega) := \sum_{E'-E=\omega}\Pi_{E'}P\,\Pi_E,
\end{align}
so that $P = \sum_{\omega\in \Bohr} P(\omega)$, where $\Bohr := \{E' - E : E,E' \in \spec{H}\}$ is the set of Bohr frequencies of $H$. Fix a positive, continuous \textbf{rate function} $\gamma:\mathbb{R}\to \mathbb{R}$ satisfying the KMS relation
\begin{align}\label{eqn:KMS}
    \gamma(\omega) = e^{-\beta\omega}\gamma(-\omega).
\end{align}
Standard examples are the heat-bath rates $\gamma(\omega) = (1+e^{\beta\omega})^{-1}$ and the Metropolis rates $\gamma(\omega) = \min(1,e^{-\beta\omega})$. Let $\cS:=\{X_k,Z_k:k=1,\hdots,n\}$ denote the set of single-site Pauli $X$ and $Z$ operators.
\begin{definition}
    The \textbf{Davies generator} is
    \begin{align}\label{eqn:davies}
        \cL_q[A] :=  \sum_{\substack{P\in\cS\\\omega \in \Bohr}}\gamma(\omega)\left(P(\omega)^\dagger A P(\omega) - \frac{1}{2}\{P(\omega)^\dagger P(\omega), A \} \right).
    \end{align}
\end{definition}
We use the subscript $q$ (for ``quantum'') to distinguish the Davies generator from the classical generator introduced below. The time-evolution $e^{t\cL_q}$ generated by $\cL_q$ models the system $H$ weakly coupled to a bath at inverse temperature $\beta$ through the jump operators $\cS$.

The Davies generator arises from a weak-coupling limit \cite{Davies1974,AlickiLendi2007} and is the usual choice for rigorous analyses of mixing times of quantum many-body systems with well-separated spectra\footnote{The Davies generator is derived using a weak-coupling limit and a rotating-wave approximation, which is appropriate when the relevant timescales can be made large compared to $1/\Delta E$, where $\Delta E$ is the minimum spacing between distinct eigenvalues of $H$ \cite{scandi-alhambra}. For general many-body Hamiltonians $\Delta E$ can shrink to $0$ as $n\to \infty$, which makes the Davies generator unphysical. This problem does not appear for stabilizer Hamiltonians, for which $\Delta E\ge 2$.}, see e.g.\ \cite{AlickiFannesHorodecki2007,AlickiFannesHorodecki2009,AlickiHorodecki4D2010,Temme2017,Stengele2025,Basso2026}. Most of these works also choose single-site Pauli jumps, which correspond to a noise model of single-site bit flips and dephasing.

\paragraph{Classical dynamics on Pauli errors.}
We now define the classical dynamics, starting with its configuration space. The $n$-qubit Pauli group $\mathcal{P}_n$ contains the scalars $\{\pm 1, \pm i\}$ as a subgroup. The quotient $\mathcal{P}_n/\{\pm 1,\pm i\}$ is the \textit{reduced Pauli group}, which is isomorphic to the set of spin configurations on $2n$ spins. We make the isomorphism explicit as follows. Let $C_2$ denote the 2-element group $\{\pm 1\}$. Label the $2n$ spins of the classical system by pairs $(i,X)$, $(i,Z)$, $i=1,\hdots,n$, and write a configuration as $\eta = (\eta_{(i,X)},\eta_{(i,Z)})_{i=1}^n \in C_2^{2n}$.
Every Pauli operator $Q\in \mathcal{P}_n$ can be written uniquely as $Q = \lambda\prod_{i=1}^n X_i^{a_i}Z_i^{b_i}$ with $\lambda\in\{\pm1,\pm i\}$ and $a_i,b_i\in\{0,1\}$. We define $\bar Q\in C_2^{2n}$ by
\begin{align}
    \bar Q_i^X := (-1)^{a_i},\qquad \bar Q_i^Z := (-1)^{b_i}.
\end{align}
In words, $\bar Q$ records where $Q$ acts as an $X$-error and where it acts as a $Z$-error. The map $Q\mapsto\bar Q$ is a group homomorphism with kernel $\{\pm1,\pm i\}$, and we write the group $C_2^{2n}$ multiplicatively.

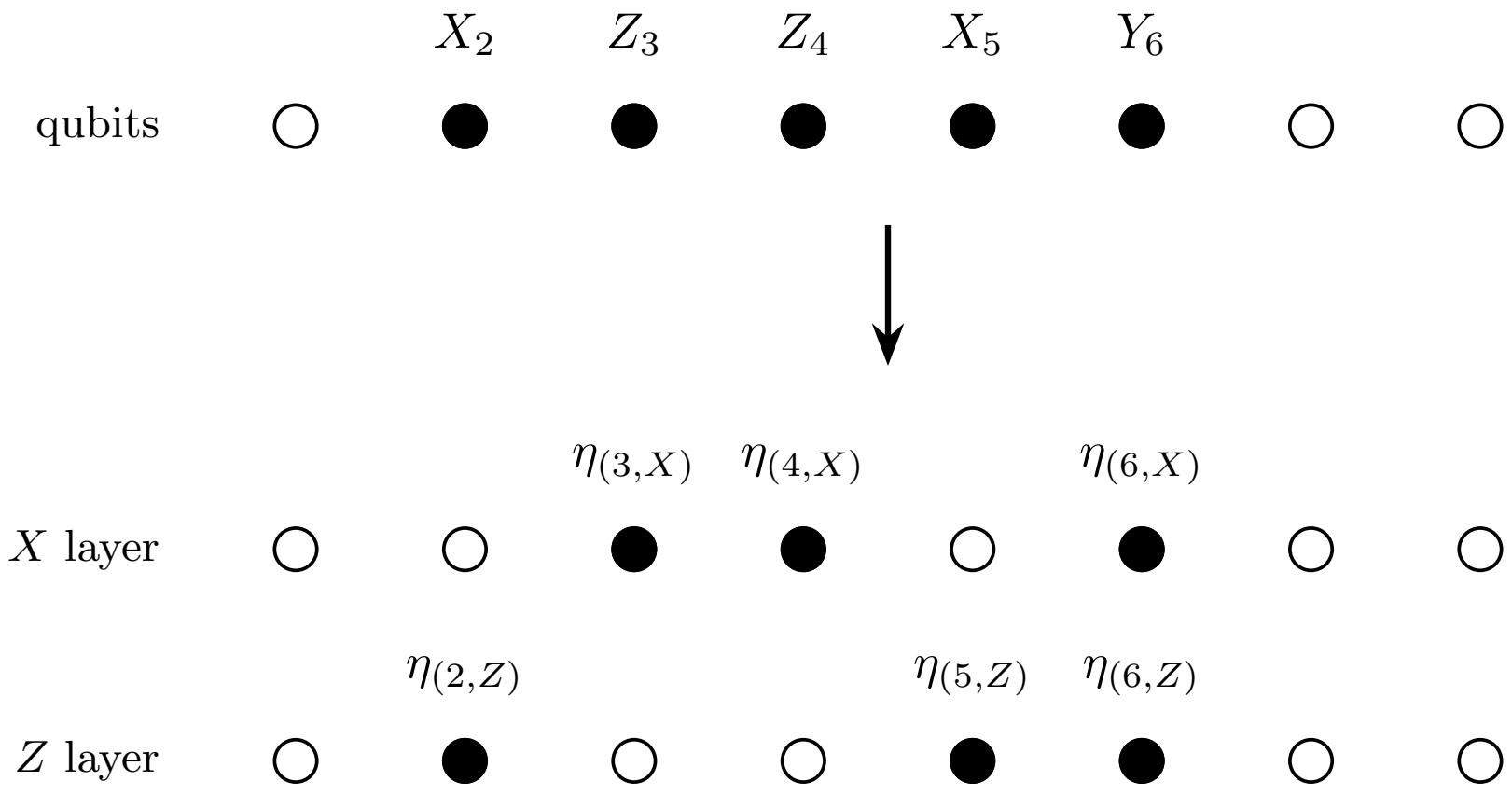
\begin{figure}[t]
    \centering
\begin{tikzpicture}[
    x=1.2cm, y=0.5cm,
    spin/.style={circle, draw=black, line width=0.7pt, minimum size=3mm, inner sep=0pt},
    selected/.style={spin, fill=black},
    oplabel/.style={font=\normalsize},
    rowlabel/.style={anchor=east, font=\small},
]
    \def\Xsites{2,5}
    \def\Zsites{3,4}
    \def\Ysites{6}

    \node[rowlabel] at (0.3,10) {qubits};
    \foreach \i in {1,...,8} \node[spin] at (\i,10) {};
    \foreach \i in \Xsites {
        \node[selected] at (\i,10) {};
        \node[oplabel] at (\i,11.3) {$X_{\i}$};
    }
    \foreach \i in \Zsites {
        \node[selected] at (\i,10) {};
        \node[oplabel] at (\i,11.3) {$Z_{\i}$};
    }
    \foreach \i in \Ysites {
        \node[selected] at (\i,10) {};
        \node[oplabel] at (\i,11.3) {$Y_{\i}$};
    }

    \draw[-{Stealth[length=3mm]}, line width=1.2pt] (4.5,8.6) -- (4.5,6.6);

    \node[rowlabel] at (0.3,4) {$X$ layer};
    \node[rowlabel] at (0.3,1) {$Z$ layer};
    \foreach \i in {1,...,8} {
        \node[spin] at (\i,4) {};
        \node[spin] at (\i,1) {};
    }
    \foreach \i in \Zsites {
        \node[selected] at (\i,4) {};
        \node[oplabel] at (\i,5.2) {$\eta_{(\i,X)}$};
    }
    \foreach \i in \Xsites {
        \node[selected] at (\i,1) {};
        \node[oplabel] at (\i,2.2) {$\eta_{(\i,Z)}$};
    }

    \foreach \i in \Ysites {
        \node[selected] at (\i,4) {};
        \node[oplabel] at (\i,5.2) {$\eta_{(\i,X)}$};
        \node[selected] at (\i,1) {};
        \node[oplabel] at (\i,2.2) {$\eta_{(\i,Z)}$};
    }

    \begin{scope}[opacity=0]
        \node[rowlabel, anchor=west] at (8.7,10) {qubits};
        \node[rowlabel, anchor=west] at (8.7,4) {$X$ layer};
        \node[rowlabel, anchor=west] at (8.7,1) {$Z$ layer};
    \end{scope}
\end{tikzpicture}%
    \caption{A stabilizer generator and the corresponding term of the classical Hamiltonian. Filled circles mark the qubits on which $g = X_2Z_3Z_4X_5Y_6$ acts nontrivially (top) and the spins in the bottom two rows that appear in $\chi_g(\eta) = \eta_{(2,Z)}\,\eta_{(3,X)}\,\eta_{(4,X)}\,\eta_{(5,Z)}\,\eta_{(6,X)}\,\eta_{(6,Z)}$. An $X$ in $g$ detects the $Z$-component of the error and a $Z$ detects the $X$-component. Since $Y$ anticommutes with both $X$ and $Z$, $Y_6$ contributes a factor from each layer.}
    \label{fig:correspondence}
\end{figure}

The reduced Pauli group inherits the following pairing from the commutation relations of $\mathcal{P}_n$:
\begin{definition}
    For $\overline{P}, \overline{Q}\in C_2^{2n}$ define $B(\overline{P}, \overline{Q})$ to be $+1$ if $P$ and $Q$ commute and $-1$ if they anticommute.
\end{definition}
The pairing $B$ is symmetric and multiplicative in each argument. Let $\cA_c:=\C[C_2^{2n}]$ denote the algebra of complex-valued functions on $C_2^{2n}$; it is the observable algebra of the classical system.
\begin{definition}
    For a Pauli operator $P$ we define the function $\chi_P\in\cA_c$ by $\chi_P(\bar Q) := B(\bar P,\bar Q)$. Since $\chi_P$ depends only on $\bar P$, we also write $\chi_{\bar P}:=\chi_P$.
\end{definition}
Since $B$ is multiplicative in each argument, each $\chi_P$ is a character of $C_2^{2n}$, i.e.\ $\chi_P(\eta\eta') = \chi_P(\eta)\chi_P(\eta')$, and $\chi_{P}\chi_{Q} = \chi_{PQ}$.
The \textbf{classical Hamiltonian} of the code is
\begin{align}\label{def:H-cl}
    H_c := -\sum_{i=1}^m\chi_{g_i}.
\end{align}
This construction has a simple geometric interpretation: for each stabilizer term in the quantum Hamiltonian, the classical Hamiltonian has a term that is the product of the corresponding elementary spin variables (see Figure \ref{fig:correspondence}). In particular it is easy to see that the classical code inherits its locality from the quantum one. For CSS codes, $H_c$ splits into a sum of two classical Hamiltonians, one for the $X$-components of the error and one for the $Z$-components.

We endow $\cA_c$ with the inner product $\langle f, h \rangle_\pi := \sum_{\eta \in C_2^{2n}}\pi(\eta)\overline{f(\eta)}h(\eta)$, where $\pi(\eta) := e^{-\beta H_c(\eta)}/Z_c$ is the Gibbs measure of $H_c$. The open-system dynamics of the classical system is the classical counterpart of the Davies dynamics:
\begin{definition}
    The \textbf{Glauber dynamics on Pauli errors} is the continuous-time Markov chain with state space $C_2^{2n}$ whose transition rate from $\eta$ to $\eta'\neq \eta$ is
    \begin{align}\label{eqn:peme-explicit}
         \cL_{c}[\eta \to \eta'] = \left\{\begin{array}{cc}
         \gamma\big(H_c(\eta') - H_c(\eta)\big)     &\text{ if } \eta' = \overline{P}\eta \text{ for some } P\in\cS, \\
            0  & \text{ otherwise. }
         \end{array}\right.
    \end{align}
    Its generator is $(\cL_cf)(\eta) = \sum_{P\in\cS}\gamma\big(H_c(\bar P\eta)-H_c(\eta)\big)\big(f(\bar P\eta)-f(\eta)\big)$.
\end{definition}
In words, from a configuration $\eta$ the error $P$ is applied at rate $\gamma(\Delta E)$, where $\Delta E$ is the energy increase from $\eta$ to $\overline{P}\eta$. Since the jumps $\eta\mapsto\bar P\eta$, $P\in\cS$, generate $C_2^{2n}$ and $\gamma>0$, the chain is irreducible.

\subsection{Main results}\label{sec:main-results}
Our main results describe both the classical and quantum dynamics in terms of a splitting of the observable algebras into an uncharged and a charged sector with respect to the stabilizer group. On the quantum side, let
\begin{align}
    \cA_q^S := \{A\in \cA_q : gAg = A \ \forall g\in S\},
\end{align}
be the set of $S$-invariant operators, and let $(\cA_q^S)^\perp$ be its orthogonal complement for the GNS inner product. On the classical side, $S$ acts by spin-flips: for $g\in S$ define $T_g:\cA_c\to \cA_c$ as $T_g[f](\eta) := f(\eta\overline{g})$ for any $f\in \cA_c$. Let
\begin{align}
    \cA_c^S := \{f\in \cA_c : T_g[f] = f \ \forall g\in S\}
\end{align}
be the set of $S$-invariant functions, and let $(\cA_c^S)^\perp$ be its orthogonal complement for $\angles{\cdot,\cdot}_\pi$.

We prove the following elementary result in Section~\ref{sec:iso-on-invariants}.
\begin{prop}\label{prop:covariance} The quantum and classical generators are covariant (aka weakly symmetric) with respect to the stabilizer group $S$. In particular, for $*\in \{q,c\}$ the generator $\cL_*$ is block-diagonal with respect to the decomposition $\cA_* = \cA_*^S\oplus (\cA_*^S)^\perp$.
\end{prop}
Our first main result concerns the uncharged sectors. It does not need the qLDPC condition: it holds for every stabilizer code, and also when $\cS$ is replaced by any finite linearly independent set of Hermitian Pauli operators.
\begin{thmalpha}[isomorphism on $S$-invariants]\label{thm:iso-on-S-invariants}
     There is an invertible linear map $\psi:\cA_c^S\to\cA_q^S$ such that $\psi \circ \cL_c|_{\cA_c^S} = \cL_q|_{\cA_q^S} \circ \psi$.
\end{thmalpha}
Note that the map $\psi$ is only a linear isomorphism. It is not a morphism of algebras (it does not respect multiplication), since $\cA_c^S$ is commutative and $\cA_q^S$ is in general non-commutative.

The second main result concerns the charged sectors and needs the qLDPC condition. Suppose that $g_1,\hdots,g_m$ define a qLDPC code with constants $\ell,w$, and define
\begin{align}\label{eqn:cbeta}
    c_\beta := \frac{\gamma_{\min}}{w\,\ell(\ell+1)\,e^{\beta\ell(w+1)}},
\end{align}
where $\gamma_{\min} := \min_{x\in [-2\ell,2\ell]}\gamma(x)$.

\begin{thmalpha}[charged-sector gaps]\label{thm:dephasing}
    Both generators are gapped on the charged sectors:
    \begin{align}
        -\cL_*|_{(\cA_*^S)^\perp}\succeq c_\beta \hspace{10mm} *\in \{q,c\}
    \end{align}
\end{thmalpha}
Theorem~\ref{thm:iso-on-S-invariants} says that on the uncharged sectors the two dynamics are the same up to a change of basis; it is proved in Section~\ref{sec:iso-on-invariants}. Theorem~\ref{thm:dephasing} says that the charged sectors mix quickly. It is proved in Section~\ref{sec:charged-sector-gaps}.

The following corollary of Theorems \ref{thm:iso-on-S-invariants} and \ref{thm:dephasing} is immediate:
\begin{corollary}\label{cor:spectra}
    Let $g_1,\hdots,g_m$ define a qLDPC code with constants $\ell,w$, and let $c_\beta$ be as in (\ref{eqn:cbeta}). Then
    \begin{align}
        \spec(-\cL_q)\cap [0,c_\beta) = \spec(-\mathcal{L}_{c})\cap [0,c_\beta),
    \end{align}
    with multiplicities.
\end{corollary}
Since both generators are ergodic, they each have a simple zero-eigenvalue, so the above corollary implies that their spectral gaps are equal whenever either gap is less than $c_\beta$.

\subsection{Applications}\label{sec:applications}
We present a few immediate applications to demonstrate the utility of the above results.
Our first application is a high-temperature bound on the Davies gap. In Appendix~\ref{sec:app-hitemp} we verify Dobrushin's condition~\cite{Dobrushin1968} for the classical Gibbs measure $\pi$ and apply Corollary~\ref{cor:spectra}.
\begin{corollary}[High-temperature mixing]\label{cor:hi-temp}
    Let $g_1,\hdots,g_m$ define a qLDPC code with constants $\ell,w\ge 1$. If $\beta<1/(4\ell w)$, then
    \[
        \gap(-\cL_c)\ge \frac{\gamma_{\min}}{2}
        \qquad\text{and}\qquad
        \gap(-\cL_q)\ge c_\beta .
    \]
\end{corollary}
This improves on previous best known results. For the Davies generator, size-uniform bounds are known for geometrically local commuting Hamiltonians on lattices \cite{KastoryanoBrandao2016}, translation-invariant CSS codes on lattices \cite{Stengele2025}, and nearest-neighbour commuting interactions on bounded-degree graphs \cite{Kochanowski2025}, which excludes stabilizer generators of weight greater than two; spin chains thermalize rapidly at every temperature \cite{Bardet2023}. For related quasi-local Gibbs samplers, Rouz\'e, Stilck Fran\c{c}a and Alhambra proved a high-temperature gap on lattices \cite{RouzeFrancaAlhambra2026}. More recently, quantum Dobrushin conditions gave rapid mixing for Hamiltonians on arbitrary bounded-degree interaction hypergraphs \cite{BakshiLiuMoitraTang2025}, and a size-independent gap for arbitrary $k$-local Hamiltonians of bounded degree and interaction strength \cite{Bergamaschi2026}. Both apply to qLDPC codes: in terms of $\ell,w$ their thresholds become $\beta<1/(10^4\ell^3w^6)$ and $\beta<1/(c^{w}\ell^2w)$ respectively, for an unspecified universal constant $c$. Corollary~\ref{cor:hi-temp} improves the threshold to $\beta<1/(4\ell w)$, by verifying Dobrushin's condition for the classical Gibbs measure $\pi$.

For the next application, consider the hypergraph product $\HGP(H_1,H_2)$ of two binary parity-check matrices~\cite{TillichZemor2014}. For a binary matrix $D$ with $k$ columns, let $\cL_D$ denote the single-bit Glauber generator on $\F_2^k$ with energy $E_D(y)=2|Dy|$ and the same rate function $\gamma$ as in~\eqref{eqn:davies}. Here $|\cdot|$ denotes Hamming weight.
\begin{corollary}[HGP gap lower bound]\label{cor:hgp}
    Suppose $H_1$ and $H_2$ have full row rank and all their row and column weights are at most $r\ge 1$. Then the Davies generator of $\HGP(H_1,H_2)$ satisfies
    \[
        \gap(-\cL_q)\ge \min\{c_\beta,\gap(-\cL_{H_1}),\gap(-\cL_{H_2})\},
    \]
    where $c_\beta$ is given by~\eqref{eqn:cbeta} with $\ell=w=2r$.
\end{corollary}
The proof in Appendix~\ref{sec:app-hgp} reduces the dynamics on the uncharged sector to a comparison with independent copies of the two factor chains.
When $H_1=H_2$ is a suitable classical expander code, these hypergraph products are self-correcting at low temperature \cite{Hong2025,Placke2024}, although their free energy is analytic at all temperatures \cite{Hong2025}. For these codes we show that, at any fixed temperature, the Davies gap is bounded below by $e^{-O(\sqrt{n})}$. For hypergraph products of random LDPC codes at sufficiently low temperature, the $S$-invariant bottlenecks of \cite{Placke2024} give a matching upper bound of order $e^{-c\sqrt{n}}$, so there the gap goes like $e^{-\Theta(\sqrt{n})}$.

Finally, let us mention some implications for toric codes in arbitrary dimension $d$. Recall that the $X$ and $Z$ layers of the $d$-dimensional toric code have the form of classical models known as Wegner $\mathbb{Z}_2$ gauge theories \cite{Wegner1971}. It is easy to check that the partition function of the toric code is that of two noninteracting $\mathbb{Z}_2$ gauge theories, so their equilibrium phase diagrams coincide. Since the classical mirror model of the 4D toric code is precisely this two-layer Wegner gauge theory, Theorems \ref{thm:iso-on-S-invariants} and \ref{thm:dephasing} give a dynamical version of this duality. As a particular consequence, the transition from fast to slow mixing in the 4D toric code occurs at the same temperature as the corresponding transition for Wegner's $M_{4,3}$ model. We conjecture that this transition coincides with the equilibrium phase transition. By Wegner duality~\cite{Wegner1971}, the critical inverse temperature is
\[
    \beta_c=-\frac12\log\tanh\beta_c^{\mathrm{Ising}},
\]
where $\beta_c^{\mathrm{Ising}}$ is the critical inverse temperature of the 4D Ising model.

\subsection{Comparison with other work}\label{sec:comparison}
Many existing works address the long-time behaviour of open-system dynamics of stabilizer codes, either by comparing to a classical generator as we do, or by adapting classical techniques to the specific quantum setting. Below, we compare the main examples of these approaches to our work.

\paragraph{Other classical comparisons.} Temme \cite{Temme2013} and Basso et al.\ \cite{Basso2025} lower-bound the Davies gap by the gap of the Pauli master equation, a classical Markov dynamics on the spectrum of $H$. Basso et al.\ show that this bound is tight when the Hamiltonian spectrum has no long arithmetic progressions, which is violated for stabilizer codes. Indeed, one can show explicitly that this gap lower-bound is not tight in our setting because the Pauli master equation discards coherences between logical states and thus does not detect slowdowns associated with self-correction. Drechsler, Oreg and Aharonov \cite{Drechsler2026} consider a classical Markov chain associated to a logical operator of a CSS code, which they use to provide a novel proof of e.g. self-correction of the 4D toric code. The scope of their work differs from ours: they consider more general open-system dynamics, but they are restricted to CSS codes and do not consider the implications of the qLDPC condition, nor do they prove spectral statements e.g. gap estimates.

\paragraph{Classical techniques adapted to the quantum setting.} Temme \cite{Temme2017} adapted the canonical paths technique~\cite{SinclairJerrum1989,Sinclair1992} to the setting of stabilizer codes to prove gap lower bounds for their Davies Lindbladians. When the code is a qLDPC, this reduces to the classical canonical path technique on the classical mirror system.

Several works \cite{Rakovszky2025,Gamarnik2024,Hong2025, Placke2024} develop quantum versions of classical bottleneck arguments~\cite[Theorem~7.4]{LevinPeres2017} and use them to prove slow mixing for several quantum systems, including particular instances of qLDPC codes.

Yin, Li, Placke and Khemani \cite{YinLiPlackeKhemani2026} extend techniques from the classical theory of spatial mixing to geometrically local stabilizer Hamiltonians to prove size-uniform gaps for the heat-bath dynamics of stabilizer codes on finite-dimensional lattices without small redundancies.

Stengele et al.\ \cite{Stengele2025} came up with quantum versions of the Dobrushin--Shlosman condition for translation-invariant CSS codes on lattices. They use this to prove \textit{rapid mixing} at high temperatures and in the confined phases of toric codes in 2 and 3 dimensions. Note that by contrast our results can only establish \textit{fast mixing} (mixing time that is linear, rather than logarithmic, in system size).

For qLDPC codes with Davies dynamics, our results show that establishing a size-independent spectral gap, or proving that the gap vanishes in the thermodynamic limit, is equivalent to establishing the corresponding statement for the classical mirror system. Thus, for these questions, one can dispense with quantum generalizations of the classical techniques discussed above and apply them directly to the classical system.

\section{Proof of Theorem~\ref{thm:iso-on-S-invariants}}\label{sec:iso-on-invariants}
We begin with an analysis of the symmetries of the two generators, which will give the decomposition into charged and uncharged sectors that is used throughout this work. Recall that $S=\langle g_1,\ldots,g_m\rangle$ denotes the stabilizer group and that $\cA_c$ is equipped with the inner product
\[
    \langle f,h\rangle_\pi := \sum_{\eta\in C_2^{2n}}\pi(\eta)\overline{f(\eta)}h(\eta),
\]
where $\pi(\eta)=e^{-\beta H_c(\eta)}/Z_c$ is the classical Gibbs measure.
\begin{lemma}\label{lem:covariance}
    For every $g\in S$, $\cL_q$ commutes with the map $A\mapsto gAg$.
\end{lemma}
\begin{proof}
    Since $g$ is a Hermitian unitary commuting with $H$, it commutes with every $\Pi_E$, so $gP(\omega)g = (gPg)(\omega)$. For a Pauli jump $P$ we have $gPg = \pm P$, hence $gP(\omega)g = \pm P(\omega)$, and the signs cancel in each term of (\ref{eqn:davies}): for example $g\big(P(\omega)^\dagger AP(\omega)\big)g = P(\omega)^\dagger(gAg)P(\omega)$. Thus $\cL_q$ commutes with $A\mapsto gAg$.
\end{proof}
\begin{lemma}\label{lem:Hc-invariance}
    $H_c(\eta\bar g) = H_c(\eta)$ for all $g\in S$ and $\eta\in C_2^{2n}$.
\end{lemma}
\begin{proof}
    Since $\chi_{g_i}$ is a character, $\chi_{g_i}(\eta\bar g) = \chi_{g_i}(\eta)\chi_{g_i}(\bar g) = \chi_{g_i}(\eta)B(\bar g_i,\bar g) = \chi_{g_i}(\eta)$, because $g_i$ and $g$ commute.
\end{proof}
\begin{lemma}\label{lem:classical-covariance}
    We have $T_g\circ \cL_c = \cL_c\circ T_g$ for every $g\in S$. Each $T_g$ is unitary for $\angles{\cdot,\cdot}_\pi$.
\end{lemma}
\begin{proof}
    By Lemma \ref{lem:Hc-invariance} and the commutativity of $C_2^{2n}$, $H_c(\eta\bar g\overline{P}) = H_c(\eta\overline{P})$ and $H_c(\eta\bar g) = H_c(\eta)$, so $(T_g\cL_cf)(\eta) = \sum_P\gamma\big(H_c(\eta\overline{P}) - H_c(\eta)\big)\big((T_gf)(\eta\overline{P}) - (T_gf)(\eta)\big) = (\cL_cT_gf)(\eta)$. By the same invariance $T_g$ preserves $\pi$, hence is unitary.
\end{proof}

Next, we establish some facts about Fourier analysis over $C_2^{2n}$.
\begin{lemma}\label{lem:dual-basis}
    $\{\chi_{\overline{P}}: \overline{P}\in C_2^{2n}\}$ is a basis of $\cA_c$.
\end{lemma}
\begin{proof}
     Clearly $\{\delta_{\overline{P}}:\overline{P}\in C_2^{2n}\}$ is a basis of $\cA_c$, where $\delta_{\overline{P}}$ denotes the delta function at $\overline{P}$. Then $\chi_{\overline{P}} = U\delta_{\overline{P}}$, where $U$ is the linear map with matrix elements $U_{\overline{P}\,\overline{Q}} = B(\overline{P},\overline{Q})$. It satisfies
     \begin{align}
         (U^\dagger U)_{\olP,\olQ} = \sum_{\olR\in C_2^{2n}}B(\olP,\olR)B(\olQ,\olR)
         = \sum_{\olR\in C_2^{2n}}B(\olP\olQ,\olR)
         = \left\{ \begin{array}{cc}
             4^n & \text{ if } \olP = \olQ, \\
             0 & \text{ otherwise,}
         \end{array}\right.
     \end{align}
     since $\olR\mapsto B(\olP\olQ,\olR)$ is a nontrivial character when $\olP\ne\olQ$. Since $U^\dagger U = 4^nI$, $U$ is invertible, which proves the lemma.
\end{proof}
The translations $T_g$ of Section~\ref{sec:setup} act diagonally in the Fourier basis:
\begin{lemma}\label{lem:dual-basis-action}
    For any $g\in S$ and $\overline{P}\in C_2^{2n}$ we have $T_g(\chi_{\overline{P}}) = B(\bar g,\overline{P})\chi_{\overline{P}}$.
\end{lemma}
\begin{proof}
    Since $\chi_{\olP}$ is a character, $(T_g\chi_{\olP})(\eta) = \chi_{\olP}(\eta\bar g) = \chi_{\olP}(\eta)\chi_{\olP}(\bar g) = B(\olP,\bar g)\chi_{\olP}(\eta)$, and $B$ is symmetric.
\end{proof}

We now construct the intertwiner, which relates the Davies dynamics of a stabilizer code to the Glauber dynamics on its Pauli errors. We write $H_q := H$ for the stabilizer Hamiltonian, to distinguish it from the classical Hamiltonian $H_c$. In this section the code need not be qLDPC, and the jumps need not be single-site: we can take $\cS$ to be any finite linearly independent set of Hermitian Pauli operators.

We will define $\psi$ by its action on a particular basis of $\cA_c^S$. Let $N(S) \subset \mathcal{P}_n$ be the normalizer of the stabilizer group\footnote{It is a standard fact that $N(S)$ coincides with $C(S)$, the centralizer of $S$.} and write $\overline{N(S)} := \{\overline{P}:P \in N(S)\}\subseteq C_2^{2n}$.
\begin{lemma}\label{lem:invariant-basis}
    The set $\{\chi_{\overline{P}} : \overline{P} \in \overline{N(S)}\}$ is a linear basis of $\cA_c^S$.
\end{lemma}
\begin{proof}
    Let $f\in \cA_c$ be arbitrary and write $f = \sum_{\olP \in C_2^{2n}} \lambda_{\olP}\chi_{\olP}$ in the basis of Lemma~\ref{lem:dual-basis}. By Lemma \ref{lem:dual-basis-action}, for any fixed $g\in S$ we have $T_gf = f$ if and only if $\lambda_{\olP}=0$ whenever $B(\bar g,\olP)=-1$. Thus $f\in \cA_c^S$ if and only if $\lambda_{\olP} = 0$ for every $\olP\notin \overline{N(S)}$.
\end{proof}
The isomorphism $\psi$ will be defined as taking each basis element $\chi_{\overline{P}}$ for $\overline{P}\in \overline{N(S)}$ to a multiple of the Pauli operator $P\in \cA_q^S$. We will just need to be careful about the choice of phase for each one. The next lemma will be used to guarantee that these phases can be chosen correctly.

\begin{lemma}\label{lem:section}
    There exists a map of sets $\iota: \overline{N(S)}\to N(S)$ such that $\overline{\iota(\olP)} = \olP$ for all $\olP\in\overline{N(S)}$, $\iota(\bar g) = g$ for all $g\in S$, and $\iota(\overline{g})\iota(\overline{P}) = \iota(\overline{g}\,\overline{P})$ for all $g\in S$ and all $\olP\in \overline{N(S)}$.
\end{lemma}
\begin{proof}
    Write $\overline{S} := \{\overline{g}: g \in S\}$. The restriction of $Q\mapsto\bar Q$ to $S$ is injective, since $S\cap \{\pm 1, \pm i\} = \{1\}$; so $\bar g\mapsto g$ is a well-defined isomorphism $\bar S\to S$. Since every element of $\overline{N(S)}$ squares to the identity, it is a vector space over $\F_2$, and $\overline{S}$ is a subspace. Choose a basis $v_1,\hdots, v_{2k}$ of $\overline{N(S)}/\overline{S}$ (here $k$ is the number of logical qubits), and for each $v_j$ choose a representative $L_j\in N(S)$ in the preimage of $v_j$ under the map $N(S)\to \overline{N(S)}/\overline{S}$. Then every element $\overline{P}\in \overline{N(S)}$ is of the form $\overline{P} = \overline{g}\, \overline{L_1}^{a_1}\cdots\overline{L_{2k}}^{a_{2k}}$ for a unique $\overline{g}\in \overline{S}$ and unique $a_1,\hdots, a_{2k}\in \{0,1\}$. We define $\iota(\overline{g}\,\overline{L_1}^{a_1}\cdots\overline{L_{2k}}^{a_{2k}}) := gL_1^{a_1}\cdots L_{2k}^{a_{2k}}$. Clearly $\overline{\iota(\olP)}=\olP$ and $\iota(\bar g) = g$.

    Let $\overline{g}\in \overline{S}$ and $\overline{P}\in \overline{N(S)}$ be arbitrary and write $\overline{P} = \overline{h}\,\overline{L_1}^{a_1}\cdots\overline{L_{2k}}^{a_{2k}}$. Then $\iota(\overline{P}) = h L_1^{a_1}\cdots L_{2k}^{a_{2k}}$, so $\iota(\overline{g})\iota(\overline{P}) = (gh)L_1^{a_1}\cdots L_{2k}^{a_{2k}} = \iota(\overline{g}\,\overline{P})$, as desired.
\end{proof}
We are now ready to define $\psi$. Let $\iota$ be as in Lemma \ref{lem:section} and define the linear map $\psi: \mathcal{A}_{c}^S \rightarrow \mathcal{A}_{q}^S$ on the basis of Lemma~\ref{lem:invariant-basis} by
\begin{align}
    \psi(\chi_{\olP}) := \iota(\olP),\qquad \olP\in\overline{N(S)}.
\end{align}
Each $\iota(\olP)$ lies in $N(S)=C(S)$, so it commutes with $S$ and lies in $\cA_q^S$. The operators $\iota(\olP)$ for distinct $\olP$ are Pauli operators that are not proportional to each other, hence linearly independent. They also span $\cA_q^S$: write $A\in \cA_q^S$ as $A = \sum_{j}\lambda_jP_j$, a linear combination of pairwise non-proportional Pauli operators. For every $g\in S$ we have $A = gAg = \sum_{j}\lambda_jB(\overline{g},\overline{P_j})P_j$, which implies that $P_j\in N(S)$ whenever $\lambda_j\ne0$. Since each such $P_j$ equals $\iota(\overline{P_j})$ up to a phase, $A$ lies in the image of $\psi$. Hence $\psi$ is a linear isomorphism.

While $\psi$ is a linear isomorphism, it is not an algebra morphism (it does not respect multiplication). However, it satisfies a weaker condition, which we explain presently. Let $\C[S]$ be the group algebra of $S$, which sits naturally as a subalgebra of both $\cA_q$ and $\cA_c$:
\begin{align}
    \C[S] &\cong \mathrm{span}(\{g : g\in S\}) \subseteq \cA_q\\
    \C[S] &\cong \mathrm{span}(\{\chi_g : g\in S\}) \subseteq \cA_c
\end{align}
This way, $\cA_c$ and $\cA_q$ are modules over $\C[S]$, and the next lemma shows that $\psi$ is a module morphism.
\begin{lemma}\label{lem:module-morphism}
    For any $g\in S$ and $f\in \cA_c^S$ we have $\psi(gf) = \psi(g)\psi(f) = \psi(f)\psi(g)$.
\end{lemma}
\begin{proof}
    This follows from the defining relation $\iota(\overline{g}\overline{P}) = \iota(\overline{g})\iota(\overline{P})$ for $g\in S$ and $\overline{P}\in \overline{N(S)}$ and the fact that $\overline{N(S)}$ forms a basis of both $\cA_q$ and $\cA_c$.
\end{proof}

To show that $\psi$ intertwines $\cL_c$ and $\cL_q$ we will use the following unified description of classical and quantum generators. For each $P\in\cS$ let $\Phi_{q,P}:\cA_q\to\cA_q$ be the map $\Phi_{q,P}(x) := P x P$, and let $\Phi_{c,P}:\cA_c\to \cA_c$ be the permutation $\Phi_{c,P}[\delta_{\overline{Q}}] := \delta_{\overline{P}\olQ}$, i.e.\ $\Phi_{c,P}[f](\eta) = f(\bar P\eta)$. For $*\in\{q,c\}$, define $\Phi_{*,P}^{s,t}$ as the following ``bi-twirled'' version of $\Phi_{*,P}$:
\begin{align}
    \Phi_{*,P}^{s,t}[x] &:= e^{isH_*}\Phi_{*,P}[e^{-isH_*}xe^{itH_*}]e^{-itH_*}  \hspace{7.5mm} x\in \cA_*
\end{align}
Finally, for $\omega \in \R$ define $\Phi_{*,P}^\omega:\cA_*\to \cA_*$ as
\begin{align}
    \Phi_{*,P}^\omega:= \lim_{T\to \infty}\frac{1}{4T^2}\iint_{[-T,T]^2}e^{i\omega(s-t)}\Phi_{*,P}^{s,t}\,dsdt.
\end{align}
The following is proved in Appendix \ref{sec:glauber-c-star}:
\begin{prop}\label{prop:unified}
    For $*\in\{q,c\}$ we have
    \begin{align}\label{eqn:unified}
        \cL_\ast[x] = \sum_{P\in\cS}\sum_{\omega\in\R}\gamma(\omega)\left(\Phi^\omega_{\ast,P}[x] - \frac12\left\{x,\Phi^\omega_{\ast,P}[\boldsymbol{1}]\right\}\right),
    \end{align}
    where for each $P$ only finitely many $\omega$ give a nonzero term.
\end{prop}
Now we are ready to proceed to the main proof in this section.
\begin{proof}[Proof of Theorem~\ref{thm:iso-on-S-invariants}]
By examining their action on basis elements one finds $\psi \circ \Phi_{c,P} = \Phi_{q,P}\circ \psi$ for every $P \in \cS$. Using this fact and Lemma \ref{lem:module-morphism} we find
\begin{align}
    \Phi^{s,t}_{q,P}[\psi(f)] &= e^{isH_q}\Phi_{q,P}[e^{-isH_q}\psi(f)e^{itH_q}]e^{-itH_q}\\
    &= \psi\big(e^{isH_c}\Phi_{c,P}[e^{-isH_c}fe^{itH_c}]e^{-itH_c}\big)\\
    &= \psi(\Phi^{s,t}_{c,P}[f]).
\end{align}
Averaging over $s,t$ gives $\Phi^\omega_{q,P}\circ\psi = \psi\circ\Phi^\omega_{c,P}$ on $\cA_c^S$ for every $\omega\in\R$. Taking $f = \boldsymbol{1}$ (note $\psi(\boldsymbol{1}) = \iota(\bar{\boldsymbol 1})=\boldsymbol{1}$) gives $\Phi^\omega_{q,P}[\boldsymbol{1}] = \psi(\Phi^\omega_{c,P}[\boldsymbol{1}])$. It is easy to check that $\Phi_{c,P}^\omega[\boldsymbol{1}] \in \mathrm{span}(\{\chi_g: g\in S\})$ so by Lemma \ref{lem:module-morphism} again $\psi$ intertwines the anticommutator terms in (\ref{eqn:unified}). This completes the proof.
\end{proof}
\section{Proof of Theorem~\ref{thm:dephasing}}\label{sec:charged-sector-gaps}
\subsection{Quantum case}\label{sec:dephasing}
Throughout this section we write $\angles{A,B} := \tr(\rho A^\dagger B)$ for the GNS inner product. All orthocomplements will be taken with respect to this inner product. We write $\|A\|_{GNS}^2 := \angles{A,A}$ and $\|A\|$ for the operator norm. The following fact is standard, see e.g.\ \cite{CarlenMaas2020}. We also prove it in Appendix \ref{sec:glauber-c-star} (Proposition~\ref{prop:glauber-gns}).
\begin{lemma}\label{lem:detailed-balance}
    $\cL_q$ is self-adjoint with respect to the GNS inner product.
\end{lemma}
Recall the sectors $\cA_q^S$ and $(\cA_q^S)^\perp$ from Section~\ref{sec:setup}.
It follows from Lemmas \ref{lem:covariance} and \ref{lem:detailed-balance} that $\cL_q$ preserves both $\cA_q^S$ and $(\cA_q^S)^\perp$, i.e.\ it is block-diagonal with respect to $\cA_q = \cA_q^S\oplus(\cA_q^S)^\perp$.

It remains to prove the quantum part of Theorem~\ref{thm:dephasing}, the lower bound on $(\cA_q^S)^\perp$. Throughout, $H$ satisfies the qLDPC condition with constants $\ell,w$. The strategy is as follows. Consider the Lindbladian
\begin{align}\label{eqn:L-synd-alt}
    \cL_{S}[A] := \frac{1}{2}\sum_{i=1}^m(g_iAg_i - A).
\end{align}
By applying stabilizer operations at random, this Lindbladian can be thought of as destroying coherence between different syndromes.
\begin{lemma}\label{lem:L-synd-decoheres}
    $-\cL_{S} \ge 1$ on $(\cA_q^S)^\perp$.
\end{lemma}
\begin{proof}
    By (\ref{eqn:L-synd-alt}) and $g_iPg_i = B(\bar g_i,\overline{P})P$, every Pauli $P$ is an eigenvector of $\cL_{S}$:
    \begin{align}
        \cL_{S}[P] = \sum_{i=1}^m\frac{B(\bar g_i,\overline{P})-1}{2}P = -\left|\{i : B(\bar g_i,\overline{P}) = -1\}\right| P.
    \end{align}
    For a character $\chi$ of $S$ let $\cA_{q,\chi}$ be the span of the Paulis $P$ with $B(\bar g,\overline{P}) = \chi(g)$ for all $g\in S$. Then $\cA_q = \bigoplus_\chi\cA_{q,\chi}$ and $\cA_q^S = \cA_{q,1}$. The subspaces $\cA_{q,\chi}$ are mutually orthogonal, since each $A\mapsto gAg$ ($g\in S$) is unitary for $\angles{\cdot,\cdot}$ and acts on $\cA_{q,\chi}$ as the scalar $\chi(g)$. By the formula above, $\cL_{S}$ acts on $\cA_{q,\chi}$ as the scalar $-|\{i : \chi(g_i) = -1\}|$. If $\chi\neq 1$ then $\chi(g_i) = -1$ for some $i$, since $g_1,\hdots, g_m$ generate $S$. Hence $-\cL_{S}\ge 1$ on $\bigoplus_{\chi\neq 1}\cA_{q,\chi} = (\cA_q^S)^\perp$.
\end{proof}
To prove the quantum part of Theorem~\ref{thm:dephasing} we show that $-\cL_{S}$ is bounded by a multiple of $-\cL_q$, by comparing their Dirichlet forms. The idea is that the Davies generator makes certain measurements on the syndromes. We will use the following Dirichlet form.
\begin{lemma}\label{lem:gns-dirichlet}
    Let $\cL_q$ be the Davies generator (\ref{eqn:davies}) with a set of jumps $\cS$ satisfying $\cS = \cS^\dagger$ and rate function $\gamma$. Then for every $A\in\cA_q$
    \begin{align}
        -\angles{A,\cL_q(A)} = \frac{1}{2}\sum_{\substack{P\in \cS\\\omega \in \Bohr}}\gamma(\omega)\|[P(\omega),A]\|_{GNS}^2.
    \end{align}
\end{lemma}
This is the case $s=0$ of \cite[Proposition~4.12]{CarlenMaas2020}, specialised to Davies generators; for completeness we give a direct proof in Appendix \ref{sec:gns-dirichlet-proof}.
Next, we have the following asymmetric continuity bounds for the GNS norm:
\begin{lemma}\label{lem:gns-multiplication}
    For all $M,A\in\cA_q$ we have
    \[
        \|MA\|_{GNS}\le\|M\|\|A\|_{GNS}
        \qquad\text{and}\qquad
        \|AM\|_{GNS}\le\|\rho^{-1/2}M\rho^{1/2}\|\|A\|_{GNS}.
    \]
\end{lemma}
\begin{proof}
    For the first bound, $\|MA\|_{GNS}^2 = \tr(M^\dagger M\,A\rho A^\dagger)\le\|M\|^2\tr(A\rho A^\dagger) = \|M\|^2\|A\|_{GNS}^2$, since $A\rho A^\dagger\ge0$. For the second, let $B := \rho^{-1/2}M\rho^{1/2}$, so that $M\rho M^\dagger = \rho^{1/2}BB^\dagger\rho^{1/2}$. Then
    \begin{align}
        \|AM\|_{GNS}^2 = \tr(A^\dagger A\,M\rho M^\dagger) = \tr(\rho^{1/2}A^\dagger A\rho^{1/2}\,BB^\dagger)\le\|B\|^2\tr(\rho^{1/2}A^\dagger A\rho^{1/2}) = \|B\|^2\|A\|_{GNS}^2.
    \end{align}
\end{proof}
For each $i=1,\hdots,m$ write
\begin{align}
    g_i = \pm\sigma_{i,1}\cdots\sigma_{i,w_i} \label{eqn:g_i-split}
\end{align} as a product of $w_i\le w$ single-site Paulis on distinct sites. Then, let
\begin{align}
    g_i = \epsilon \tilde{\sigma}_{i,1}\cdots\tilde{\sigma}_{i,\tilde{w}_{i}}
\end{align}
be the result of splitting each Pauli $Y$ in (\ref{eqn:g_i-split}) as $Y = iXZ$, with $\epsilon
\in \{\pm 1, \pm i\}$ a phase. For $1\le j\le \tilde{w}_i\le 2w$ write $P_{i,<j} := \tilde\sigma_{i,1}\cdots\tilde\sigma_{i,j-1}$ and $P_{i,>j} := \tilde\sigma_{i,j+1}\cdots\tilde\sigma_{i,\tilde{w}_i}$.
\begin{lemma}\label{lem:ite-normbound}
    For all $i$ and $j$ we have $\|\rho^{-1/2}P_{i,>j}\,\rho^{1/2}\|\le e^{\beta\ell\lceil w/2\rceil}$.
\end{lemma}
\begin{proof}
    Let $P := P_{i,>j}$ and $J_P := \{k : Pg_k = -g_kP\}$. Since $\rho^{\mp1/2}\propto e^{\mp\frac\beta2\sum_kg_k}$, the factors with $k\notin J_P$ commute with $P$ and cancel, and
    \begin{align}
        \rho^{-1/2}P\rho^{1/2} = e^{-\frac{\beta}{2}\sum_{k\in J_P}g_k}\,P\,e^{\frac{\beta}{2}\sum_{k\in J_P}g_k} = e^{-\beta\sum_{k\in J_P}g_k}P,
    \end{align}
    from which it follows that $\|\rho^{-1/2}P\rho^{1/2}\| \le e^{\beta|J_P|}$. Let $a$ be the Pauli weight of $P_{i,<j}\tilde{\sigma}_{i,j}$ and let $b$ be the Pauli weight of $P_{i,>j}$, so that $a+b = w_i+1$ if $\tilde{\sigma}_{i,j}$ is the $X$ factor of a split Pauli $Y$, and $a+b = w_i$ otherwise. By the qLDPC condition, $P$ anticommutes with at most $\ell b$ generators so we have $|J_P|\le \ell b$.
    On the other hand $g_i = \epsilon P_{i,<j}\,\tilde{\sigma}_{i,j}\,P$ commutes with every $g_k$, so $P$ anticommutes with $g_k$ if and only if $P_{i,<j}\tilde{\sigma}_{i,j}$ does, and hence $|J_P|\le \ell a$. Thus $|J_P|\le \ell\min(a,b)$. Since $a$ and $b$ are integers with $a+b\le w_i+1$, we have $\min(a,b)\le\lceil w_i/2\rceil\le\lceil w/2\rceil$.
\end{proof}
Let $\sigma$ be a single-site Pauli and let $\ell'\le \ell$ be the number of generators anticommuting with it. The operator $\sigma$ maps each syndrome subspace to the one in which the signs of these $\ell'$ generators are flipped, and each flip changes the energy by $\pm 2$, so
\begin{align}\label{eqn:bohr-single-site}
    \sigma(\omega) = 0 \quad\text{unless}\quad \omega\in\{-2\ell',-2\ell'+4,\hdots,2\ell'\}.
\end{align}
In particular $\sigma$ has at most $\ell+1$ nonzero components $\sigma(\omega)$, all with $\omega\in[-2\ell,2\ell]$. Recall from (\ref{eqn:cbeta}) that
\begin{align}\label{eqn:gamma-min}
    \gamma_{\min} = \min_{\omega\in[-2\ell,2\ell]}\gamma(\omega).
\end{align}
\begin{remark}
     For heat-bath rates $\gamma(\omega) = (1+e^{\beta\omega})^{-1}$ we have $\gamma_{\min} = (1+e^{2\beta \ell})^{-1}$. For Metropolis rates $\gamma(\omega) = \min(1,e^{-\beta\omega})$ we have $\gamma_{\min} = e^{-2\beta \ell}$.
\end{remark}
Recall that we set $c_\beta = \frac{\gamma_{\min}}{w\,\ell(\ell+1)\,e^{\beta\ell(w+1)}}$ with $\gamma_{\mathrm{min}} = \min_{x\in[-2\ell, 2\ell ]}\gamma(x)$. Below we write $\tilde w := \max_i\tilde w_i\le 2w$, and we use $2\lceil w/2\rceil\le w+1$.
\begin{prop}\label{prop:quantum-relative-bound}
    We have $-\cL_S \le -c_\beta^{-1} \cL_q$.
\end{prop}
\begin{proof}
    We compare the Dirichlet forms. Since each $g_i$ commutes with $H$, we have $g_i(\omega) = 0$ for $\omega\neq 0$, so $\cL_S$ is the Davies generator with jumps $g_1,\hdots,g_m$ and any rate function with $\gamma(0) = \frac12$, such as the heat-bath rates. By Lemma~\ref{lem:gns-dirichlet} its Dirichlet form is
    \begin{align}
        -\angles{A,\cL_S(A)} = \frac{1}{4}\sum_{i=1}^m \|[g_i,A]\|_{GNS}^2.
    \end{align}
    Repeated application of the Leibniz rule to $[g_i,A]$ yields
    \begin{align}
        [g_i,A] = \epsilon\sum_{j=1}^{\tilde w_i}P_{i,<j}[\tilde\sigma_{i,j},A]P_{i,>j}.
    \end{align}
    Applying Lemmas \ref{lem:gns-multiplication} and \ref{lem:ite-normbound} to each term yields
    \begin{align}
        \|[g_i,A]\|_{GNS} \le e^{\beta\ell\lceil w/2\rceil}\sum_{j=1}^{\tilde w_i}\|[\tilde\sigma_{i,j},A]\|_{GNS}.
    \end{align}
    Using this and the elementary inequality $\left(\sum_{i=1}^N|a_i|\right)^2 \le N \sum_{i=1}^N |a_i|^2$, we have
    \begin{align}
        \frac{1}{4}\sum_{i=1}^m \|[g_i,A]\|_{GNS}^2
        \le \frac{1}{4}\tilde w\,e^{2\beta\ell\lceil w/2\rceil}\sum_{i=1}^m \sum_{j=1}^{\tilde w_i} \|[\tilde\sigma_{i,j},A]\|_{GNS}^2.
    \end{align}
    Each $\tilde\sigma_{i,j}$ is one of $X_k,Z_k$, and each of these appears in the above sum at most $\ell$ times, since at most $\ell$ generators act on site $k$. So we have
    \begin{align}
        \frac{1}{4}\sum_{i=1}^m \|[g_i,A]\|_{GNS}^2 \le \frac{1}{4}\ell\tilde w\,e^{2\beta\ell\lceil w/2\rceil}\sum_{k=1}^n \sum_{\alpha=x,z} \|[\sigma_{\alpha}^k,A]\|_{GNS}^2.
    \end{align}
    Moreover, each single-site Pauli $\sigma$ has at most $\ell+1$ nonzero components $\sigma(\omega)$, so
    \begin{align}
        \|[\sigma,A]\|_{GNS}^2 \le \left(\sum_\omega\|[\sigma(\omega),A]\|_{GNS}\right)^2\le (\ell+1)\sum_\omega\|[\sigma(\omega),A]\|_{GNS}^2.
    \end{align}
    Putting these facts together,
    \begin{align}
        -\angles{A,\cL_S(A)} &= \frac{1}{4}\sum_{i=1}^m \|[g_i,A]\|_{GNS}^2\\
        &\le  \frac{1}{4}\ell\tilde w\,e^{2\beta\ell\lceil w/2\rceil}\sum_{k=1}^n \sum_{\alpha=x,z} \|[\sigma_{\alpha}^k,A]\|_{GNS}^2\\
        &\le \frac{1}{4}\ell\tilde w(\ell+1)e^{2\beta\ell\lceil w/2\rceil}\sum_{k=1}^n \sum_{\alpha=x,z} \sum_{|\omega|\le 2\ell}\|[\sigma_{\alpha}^k(\omega),A]\|_{GNS}^2\\
        &\le \frac{\ell\tilde w(\ell+1)e^{2\beta\ell\lceil w/2\rceil}}{4\gamma_{\min}}\sum_{k=1}^n \sum_{\alpha=x,z} \sum_{|\omega|\le 2\ell}\gamma(\omega)\|[\sigma_{\alpha}^k(\omega),A]\|_{GNS}^2\\
        &\le \frac{\ell\tilde w(\ell+1)e^{2\beta\ell\lceil w/2\rceil}}{2\gamma_{\min}}\left(-\angles{A,\cL_q(A)}\right)\\
        &\le -c_\beta^{-1}\angles{A,\cL_q(A)},
    \end{align}
    where in the second-last line we used the fact that the jump set contains $X_k$ and $Z_k$ for every $k$, and all terms in the Dirichlet form are nonnegative.
\end{proof}
Finally, the quantum part of Theorem~\ref{thm:dephasing} follows from Lemma~\ref{lem:L-synd-decoheres} and Proposition~\ref{prop:quantum-relative-bound}: $\cL_q$ is self-adjoint and preserves $(\cA_q^S)^\perp$, and for $A\in(\cA_q^S)^\perp$ we have $-\angles{A,\cL_qA}\ge c_\beta\big(-\angles{A,\cL_SA}\big)\ge c_\beta\|A\|_{GNS}^2$.
\begin{remark}
    The proof uses only the single-site terms of the Davies generator, and each term of the Dirichlet form is nonnegative. So the quantum part of Theorem~\ref{thm:dephasing}, and with it Corollary~\ref{cor:spectra}, also hold if further Pauli jumps are added to $\cS$ (on both sides), with the same constant.
\end{remark}

\subsection{Classical case}\label{sec:classical-dephasing}
In this section we prove the classical part of Theorem~\ref{thm:dephasing}. Recall the translations $T_g$ and the sectors $\cA_c^S$, $(\cA_c^S)^\perp$ from Section~\ref{sec:setup}. We write $\angles{f,h}_\pi := \sum_\eta\pi(\eta)\overline{f(\eta)}h(\eta)$ and $\|f\|_\pi^2 := \angles{f,f}_\pi$, where $\pi\propto e^{-\beta H_c}$ is the Gibbs measure of the classical Hamiltonian (\ref{def:H-cl}). Since $\cA_c$ is commutative, this is also its GNS inner product.

The argument for the lower bound mirrors the quantum one: we compare the Dirichlet form of $\cL_c$ with that of a stabilizer-translation generator whose gap on $(\cA_c^S)^\perp$ is explicit. Throughout, $g_1,\hdots,g_m$ define a qLDPC code with constants $\ell,w$.
For each $P\in\cS$ let $\kappa_P(\eta) := \pi(\eta)\gamma\big(H_c(\eta\overline{P}) - H_c(\eta)\big)$ be the equilibrium flow along the edge $\eta\to\eta\overline{P}$. The KMS relation (\ref{eqn:KMS}) gives the detailed-balance equality
\begin{align}\label{eqn:edge-symmetry}
    \kappa_P(\eta\overline{P}) = \kappa_P(\eta).
\end{align}
\begin{lemma}\label{lem:classical-dirichlet}
    $\cL_c$ is self-adjoint with respect to $\angles{\cdot,\cdot}_\pi$, and for all $f\in\cA_c$
    \begin{align}
        \mathcal{E}_c(f) := -\angles{f,\cL_c f}_\pi = \frac{1}{2}\sum_{P\in\cS}\sum_{\eta\in C_2^{2n}}\kappa_P(\eta)\big|f(\eta\overline{P}) - f(\eta)\big|^2.
    \end{align}
\end{lemma}
\begin{proof}
    We have $\angles{f,\cL_c h}_\pi = \sum_P\sum_\eta\kappa_P(\eta)\overline{f(\eta)}\big(h(\eta\overline{P}) - h(\eta)\big)$. Substituting $\eta\mapsto\eta\overline{P}$ and using (\ref{eqn:edge-symmetry}), this also equals $\sum_P\sum_\eta\kappa_P(\eta)\overline{f(\eta\overline{P})}\big(h(\eta) - h(\eta\overline{P})\big)$. Averaging the two expressions,
    \begin{align}
        \angles{f,\cL_c h}_\pi = -\frac{1}{2}\sum_{P}\sum_\eta\kappa_P(\eta)\overline{\big(f(\eta\overline{P}) - f(\eta)\big)}\big(h(\eta\overline{P}) - h(\eta)\big),
    \end{align}
    which is Hermitian in $(f,h)$. Setting $h=f$ gives the formula.
\end{proof}
Define the stabilizer-translation generator
\begin{align}
    \cL_{c,S} := \frac{1}{2}\sum_{i=1}^m(T_{g_i} - 1).
\end{align}
\begin{lemma}\label{lem:classical-synd}
    For all $f\in\cA_c$,
    \begin{align}
        \mathcal{E}_{c,S}(f) := -\angles{f,\cL_{c,S}f}_\pi = \frac{1}{4}\sum_{i=1}^m\|T_{g_i}f - f\|_\pi^2,
    \end{align}
    and $-\cL_{c,S}\ge 1$ on $(\cA_c^S)^\perp$.
\end{lemma}
\begin{proof}
    By $S$-invariance of $H_c$ each $T_{g_i}$ preserves $\pi$, so it is a unitary involution on $(\cA_c,\angles{\cdot,\cdot}_\pi)$, hence self-adjoint, and $\|T_{g_i}f - f\|_\pi^2 = 2\|f\|_\pi^2 - 2\angles{f,T_{g_i}f}_\pi$. Summing gives the formula.

    For a homomorphism $\lambda:S\to\{\pm1\}$ let $\cA_{c,\lambda} := \{f : T_gf = \lambda(g)f \text{ for all } g\in S\}$. The operators $T_g$, $g\in S$, form a commuting family of self-adjoint unitaries, so $\cA_c = \bigoplus_\lambda\cA_{c,\lambda}$ orthogonally, with $\cA_c^S = \cA_{c,1}$. On $\cA_{c,\lambda}$, $\cL_{c,S}$ acts as the scalar $-|\{i : \lambda(g_i) = -1\}|$. If $\lambda\neq 1$, this is bounded above by $-1$, since $g_1,\hdots,g_m$ generate $S$.
\end{proof}
For $\xi\in C_2^{2n}$ let $T_\xi[h](\eta) := h(\eta\xi)$, so that $T_g = T_{\bar g}$, and define the quantity
\begin{align}
    u(\xi):=\max_{\eta\in C_2^{2n}}|H_c(\xi \eta) - H_c(\eta)|.
\end{align}
It is easy to check that for every $h\in \C[C_2^{2n}]$ we have
\begin{align}
    \|T_\xi h \|_{\pi} \le e^{\beta u(\xi)/2}\|h\|_\pi
\end{align}
and that $u(\xi)$ satisfies the bound $u(\xi)\le 2\ell |\xi|$ where $|\xi|$ is the number of sites $j$ where $\xi$ takes the value $-1$ on the bit $(j,X)$ or the bit $(j,Z)$.
\begin{prop}\label{prop:classical-comparison}
    For all $f\in\cA_c$ we have $\mathcal{E}_{c,S}(f)\le \frac{c_\beta^{-1}}{\ell+1}\mathcal{E}_c(f)$.
\end{prop}
\begin{proof}
    Fix $i$ and decompose $g_i = \epsilon\tilde\sigma_{i,1}\cdots\tilde\sigma_{i,\tilde w_i}$ as in Section~\ref{sec:dephasing}, where each $\tilde\sigma_{i,j}$ is a single-site $X$ or $Z$ and the two factors coming from a $Y$ are adjacent. For $1\le j \le \tilde{w}_i$ let $\xi_{i,j}:= \overline{\tilde{\sigma}_{i,j}}\in C_2^{2n}$, and for $0\le j\le\tilde w_i$ let $\xi_{i,\le j} := \xi_{i,1}\cdots\xi_{i,j}$ (with $\xi_{i,\le 0} := 1$) and $\xi_{i,>j} := \xi_{i,j+1}\cdots\xi_{i,\tilde{w}_i}$, so that $\xi_{i,\le j}\xi_{i,>j} = \bar g_i$. Since $H_c(\eta\bar g_i) = H_c(\eta)$ for all $\eta$ (Lemma~\ref{lem:Hc-invariance}), we have $u(\xi_{i,\le j}) = u(\xi_{i,>j})$. Every site where $\xi_{i,\le j}$ or $\xi_{i,>j}$ is nontrivial lies in the support of $g_i$, and it is counted in both $|\xi_{i,\le j}|$ and $|\xi_{i,>j}|$ only if it carries a $Y$ split into $\tilde\sigma_{i,j}$ and $\tilde\sigma_{i,j+1}$. Hence $|\xi_{i,\le j}| + |\xi_{i,>j}|\le w_i+1$, and as in the proof of Lemma~\ref{lem:ite-normbound},
    \begin{align}
        u(\xi_{i,\le j}) \le 2\ell\min\big(|\xi_{i,\le j}|,|\xi_{i,>j}|\big) \le \ell(w+1).
    \end{align}

    Writing $f - T_{g_i}f = \sum_{j=1}^{\tilde{w}_i}T_{\xi_{i,\le j-1}}(f - T_{\xi_{i,j}}f)$ and using $\tilde w_i\le 2w$, we have
    \begin{align}
        \|f - T_{g_{i}}f\|_\pi^2 &\le \left(\sum_{j=1}^{\tilde{w}_i}\|T_{\xi_{i,\le j-1}}(f - T_{\xi_{i,j}}f)\|_{\pi}\right)^2\\
        &\le 2w\sum_{j=1}^{\tilde{w}_i}\|T_{\xi_{i,\le j-1}}(f - T_{\xi_{i,j}}f)\|_{\pi}^2\\
        &\le 2we^{\beta\ell(w+1)}\sum_{j=1}^{\tilde{w}_i}\|f - T_{\xi_{i,j}}f\|_{\pi}^2.
    \end{align}
    Each $\sigma\in\cS$ equals $\tilde\sigma_{i,j}$ for at most $\ell$ pairs $(i,j)$, since at most $\ell$ generators act on each site. Summing over $i=1,\hdots,m$ and using Lemma~\ref{lem:classical-synd} we get
    \begin{align}
        \mathcal{E}_{c,S}(f) = \frac14\sum_{i=1}^m\|f - T_{g_i}f\|_\pi^2 \le \frac{1}{2}w\ell e^{\beta\ell(w+1)}\sum_{\sigma \in \cS}\|f - T_{\sigma}f\|_\pi^2. \label{eqn:prop-classical-comparison-1}
    \end{align}
    Each $\sigma\in\cS$ has $u(\bar\sigma) \le 2\ell$, so $\gamma\big(H_c(\eta\bar\sigma) - H_c(\eta)\big)\ge\gamma_{\min}$ and
    \begin{align}
        \|f-T_\sigma f\|_{\pi}^2 &= \sum_\eta \pi(\eta)|f(\eta\bar\sigma) - f(\eta)|^2\\
        &\le \gamma_{\min}^{-1}\sum_{\eta}\kappa_\sigma(\eta)|f(\eta\bar\sigma) - f(\eta)|^2.
    \end{align}
    Summing over $\sigma\in\cS$, Lemma~\ref{lem:classical-dirichlet} gives $\sum_{\sigma\in\cS}\|f-T_\sigma f\|_\pi^2\le 2\gamma_{\min}^{-1}\mathcal{E}_c(f)$. Together with (\ref{eqn:prop-classical-comparison-1}) this gives
    \begin{align}
         \mathcal{E}_{c,S}(f)\le\frac{w\ell e^{\beta\ell(w+1)}}{\gamma_{\min}}\mathcal{E}_c(f) = \frac{c_\beta^{-1}}{\ell+1}\mathcal{E}_c(f).
    \end{align}
\end{proof}
\begin{proof}[Proof of Theorem~\ref{thm:dephasing}, classical part]
    Self-adjointness is Lemma~\ref{lem:classical-dirichlet}. By Lemma~\ref{lem:classical-covariance}, $\cL_c$ commutes with the unitaries $T_g$, so it preserves $\cA_c^S$, and by self-adjointness also $(\cA_c^S)^\perp$. For $f\in(\cA_c^S)^\perp$, Proposition \ref{prop:classical-comparison} and Lemma \ref{lem:classical-synd} give $-\angles{f,\cL_c f}_\pi = \mathcal{E}_c(f)\ge (\ell+1)c_\beta\,\mathcal{E}_{c,S}(f)\ge c_\beta\|f\|_\pi^2$. Since $\cL_c$ is self-adjoint on $(\cA_c^S)^\perp$, the theorem follows.
\end{proof}
\begin{remark}
    As in Section~\ref{sec:dephasing}, the theorem remains true if more jumps are added to $\cS$.
\end{remark}

\section*{Acknowledgements}
I wish to thank Michael Ragone, Samuel Scalet, Simone Warzel, Victor Albert, Alexey Gorshkov, and Thiago Bergamaschi for helpful discussions.

\section*{AI statement}
The author developed the main theorems and proof strategies before receiving substantial assistance from AI. Anthropic's Claude Opus 5.5 suggested the second application, the lower bound on the Davies gap of hypergraph product codes. Claude Opus 5.5 and OpenAI's ChatGPT 6 were used to aid in writing. Appendix~\ref{sec:app-proofs} (proofs of the applications) was written with OpenAI's \mbox{ChatGPT 6.3 Astra}.

\printbibliography

\appendix

\section{Proofs of the applications}\label{sec:app-proofs}
This appendix contains the proofs of the results stated in Section~\ref{sec:applications}.

\subsection{High-temperature mixing}\label{sec:app-hitemp}
We prove Corollary~\ref{cor:hi-temp}. Label the $2n$ classical spins by $i$ and let $\pi_i(\cdot\mid\eta)$ be the conditional law of spin $i$ given all the other spins in $\eta$. Write $\eta^j$ for the configuration obtained by flipping spin $j$. The influence of $j$ on $i$ is
\[
    C_{ij}:=\max_\eta
    \big\|\pi_i(\cdot\mid\eta)-\pi_i(\cdot\mid\eta^j)\big\|_{\mathrm{TV}}
    =\max_\eta\big|\pi_i(+1\mid\eta)-\pi_i(+1\mid\eta^j)\big| .
\]
In particular $C_{ii}=0$. Dobrushin's condition~\cite{Dobrushin1968} is that $\alpha:=\max_i\sum_j C_{ij}<1$.

Write $\chi_{g_a}(\eta)=\prod_{i\in I_a}\eta_i$. Collecting the terms in the Hamiltonian that contain $i$ gives
\[
    \pi_i(+1\mid\eta)=\frac{1+\tanh(\beta h_i(\eta))}{2},
    \qquad h_i(\eta)=\sum_{a:\,i\in I_a}\prod_{k\in I_a\setminus\{i\}}\eta_k .
\]
For $j\ne i$, flipping $j$ reverses the sign of precisely those summands in $h_i$ for which $j\in I_a$. Since $\tanh$ is $1$-Lipschitz, each such summand contributes at most $\beta$ to the change in the conditional probability. Hence
\[
    C_{ij}\le\beta\,|\{a:i,j\in I_a\}|,\qquad
    \sum_j C_{ij}\le\beta\sum_{a:\,i\in I_a}(|I_a|-1)
    \le\beta\ell(2w-1).
\]
Indeed, at most $\ell$ generators involve spin $i$, and each generator involves at most $2w$ spins since a Pauli $Y$ contributes both spins at its qubit. Thus $\alpha<1/2$ whenever $\beta<1/(4\ell w)$.

\paragraph{From the influence bound to the gap.}
Let $\cL_{\mathrm{HB}}$ denote the classical generator~\eqref{eqn:peme-explicit} with heat-bath rates $(1+e^{\beta\omega})^{-1}$. This generator resamples each spin at rate one from its conditional law. Applying Wu's spectral gap estimate~\cite[Theorem~2.1]{Wu2006} with the discrete metric on $C_2$ gives
\[
    \gap(-\cL_{\mathrm{HB}})\ge 1-r_{\mathrm{sp}}(C)\ge 1-\alpha,
\]
where $r_{\mathrm{sp}}(C)$ is the spectral radius of $C$, bounded by its maximum row sum.

Finally, every single-spin flip changes $H_c$ by at most $2\ell$. Its rate under $\cL_c$ is therefore at least $\gamma_{\min}$, while its heat-bath rate is at most one. Both chains have stationary measure $\pi$, so Lemma~\ref{lem:classical-dirichlet} gives
\[
    -\angles{f,\cL_c f}_\pi
    \ge -\gamma_{\min}\angles{f,\cL_{\mathrm{HB}}f}_\pi .
\]
Taking the infimum over mean-zero unit vectors gives $\gap(-\cL_c)\ge\gamma_{\min}(1-\alpha)\ge\gamma_{\min}/2$. Since $c_\beta\le\gamma_{\min}/2$ by~\eqref{eqn:cbeta}, Corollary~\ref{cor:spectra} excludes any Davies eigenvalue in $(0,c_\beta)$, as claimed.

\subsection{HGP gap lower bound}\label{sec:app-hgp}

Let $H_i\in\F_2^{m_i\times n_i}$ satisfy the hypotheses of Corollary~\ref{cor:hgp}. The qubits of $\HGP(H_1,H_2)$ come in two blocks, $A$ indexed by pairs of bits and $B$ indexed by pairs of checks. Write $\cL_c=\cL_A+\cL_B$ according to the block on which each flip acts. Each flip commutes with stabilizer translations, and these translations preserve the energy. Thus both generators preserve $\cA_c^S$, and we denote their restrictions by $\cL_A^S$ and $\cL_B^S$.

Our first step is to discard all flips on $B$. This leaves only the flips on the array of bit pairs, whose rows and columns will carry the two factor dynamics.

\begin{lemma}[Monotonicity]\label{lem:hgp-monotonicity}
    On $\cA_c^S$ we have
    \[
        -\cL_c^S\succeq -\cL_A^S.
    \]
\end{lemma}
\begin{proof}
    Each flip on $B$ contributes a nonnegative term to the Dirichlet form by Lemma~\ref{lem:classical-dirichlet}. Hence $-\cL_B^S\succeq 0$.
\end{proof}

On the full error space this comparison would give a trivial gap bound, since every function of the errors on $B$ lies in the kernel of $\cL_A$. The key observation is that every stabilizer orbit contains an error supported on $A$. Thus an $S$-invariant observable is determined by its values on such errors.

To make this precise, write an error as $X^xZ^z$ up to phase, with $x=(x_A,x_B)$ and $z=(z_A,z_B)$, where
\[
    x_A,z_A\in\F_2^{n_1\times n_2},\qquad
    x_B,z_B\in\F_2^{m_1\times m_2}.
\]
Let $\pi_A$ be the Gibbs measure conditioned on $x_B=z_B=0$ and define the restriction map
\[
    R:\cA_c^S\longrightarrow L^2(\pi_A),\qquad
    (Rf)(x_A,z_A)=f\big((x_A,0),(z_A,0)\big).
\]
On this slice we compare the dynamics with independent copies of the $H_1$ chain on the columns of $z_A$ and the $H_2$ chain on the rows of $x_A$. Ordering the tensor factors as $z_A,x_A$, let
\[
    G=G_Z\otimes I+I\otimes G_X,\qquad
    G_Z=\sum_{j=1}^{n_2}\cL_{H_1}^{(j,\mathrm{col})},\qquad
    G_X=\sum_{i=1}^{n_1}\cL_{H_2}^{(i,\mathrm{row})}.
\]

\begin{lemma}[Gauge fixing]\label{lem:hgp-gauge-fixing}
    The map $R$ is a constant-preserving isometry satisfying $R\cL_A^S=GR$. In particular,
    \[
        -\cL_A^S=R^*(-G)R.
    \]
\end{lemma}
\begin{proof}
    The $X$- and $Z$-stabilizers of the hypergraph product have supports
    \begin{align*}
        s_X(u)&=(H_1^T u,\,uH_2^T), & u&\in\F_2^{m_1\times n_2},\\
        s_Z(v)&=(vH_2,\,H_1v), & v&\in\F_2^{n_1\times m_2}.
    \end{align*}
    For any fixed $x_B,z_B$, full row rank lets us solve
    \[
        uH_2^T=x_B,\qquad H_1v=z_B.
    \]
    Adding $s_X(u)$ to $x$ and $s_Z(v)$ to $z$ maps the slice with these fixed errors bijectively onto the slice $x_B=z_B=0$. This translation preserves the energy and every $f\in\cA_c^S$. Consequently
    \[
        \mathbb E_\pi\big[|f|^2\mid x_B,z_B\big]=\|Rf\|_{\pi_A}^2.
    \]
    Averaging gives $\|f\|_\pi=\|Rf\|_{\pi_A}$, and $R$ preserves constants by definition.

    It remains to identify the flip rates on the slice $x_B=z_B=0$. The stabilizer generators correspond to taking $u$ or $v$ with a single nonzero entry. Taking binary inner products of $x$ with the $Z$-generators and of $z$ with the $X$-generators gives the syndromes $x_AH_2^T$ and $H_1z_A$, respectively. Thus, up to an additive constant, the energy on this slice is
    \[
        2|x_AH_2^T|+2|H_1z_A|
        =\sum_{i=1}^{n_1} E_{H_2}((x_A)_{i,:}^T)
         +\sum_{j=1}^{n_2} E_{H_1}((z_A)_{:,j}).
    \]
    Each flip on $A$ stays in the slice and changes a single summand, so its rate agrees with the corresponding rate of $G$. Hence $R\cL_A^S=GR$. Multiplying on the left by $R^*$ gives the claim since $R^*R=I$.
\end{proof}

Thus $\cL_A^S$ is unitarily equivalent to the restriction of $G$ to $\operatorname{ran}R$. This range can be proper, since $Rf$ is still invariant under stabilizers with $uH_2^T=0$ and $H_1v=0$. A lower bound on the gap of the full product chain therefore suffices.

\begin{proof}[Proof of Corollary~\ref{cor:hgp}]
    Products of factor eigenfunctions form an eigenbasis of $G$, with eigenvalues given by sums of the factor eigenvalues. Hence
    \[
        \gap(-G)=\min\{\gap(-\cL_{H_1}),\gap(-\cL_{H_2})\}=: \lambda.
    \]
    Let $\Pi_A$ and $\Pi$ be the orthogonal projections onto the constants in $L^2(\pi_A)$ and $\cA_c^S$, respectively. Since $R$ is a constant-preserving isometry, $R^*\Pi_A R=\Pi$. Lemmas~\ref{lem:hgp-monotonicity} and~\ref{lem:hgp-gauge-fixing} now give
    \[
        -\cL_c^S\succeq -\cL_A^S
        = R^*(-G)R
        \succeq \lambda R^*(I-\Pi_A)R
        = \lambda(I-\Pi).
    \]
    By Theorem~\ref{thm:iso-on-S-invariants}, $\gap(-\cL_q^S)=\gap(-\cL_c^S)\ge\lambda$. Each stabilizer generator uses one row of one factor and one column of the other, and each qubit occurs in at most $r$ generators of each type. We may therefore take $\ell=w=2r$ in Theorem~\ref{thm:dephasing}, which bounds the charged sector from below by $c_\beta$. Combining the two sectors gives $\gap(-\cL_q)\ge\min\{c_\beta,\lambda\}$.
\end{proof}

\paragraph{Identical factors.}
For $H_1=H_2=D$ with $D$ of size $m\times k$, the number of qubits is $n=k^2+m^2$. To see the resulting scale of the bound, let $\mu$ be the Gibbs measure of $E_D$ and $\nu$ the uniform measure. The ratio of the minimum to the maximum of $\mu/\nu$ is at least $e^{-2\beta m}$. In the Dirichlet form we can bound $\mu/\nu$ from below by its minimum and every rate by $\gamma_{\min}$. In the variance $\inf_a\mathbb E_\mu |f-a|^2$ we can bound $\mu/\nu$ from above by its maximum. Since independent rate-one bit flips have gap $2$, this gives
\[
    \gap(-\cL_D)\ge 2\gamma_{\min}e^{-2\beta m}
    \ge 2\gamma_{\min}e^{-\beta\sqrt{2n}},
\]
where $m\le k$ by full row rank. This lower bound requires no expansion hypothesis.

\section{Glauber dynamics on \texorpdfstring{C$^*$}{C*}-algebras}\label{sec:glauber-c-star}
In this appendix we define Glauber dynamics on an arbitrary finite-dimensional C$^*$-algebra $\cA$. When $\cA = \cB(\cH)$ this specializes to the Davies generator \cite{Davies1974}, and when $\cA$ is commutative it specializes to the classical Glauber dynamics \cite{Glauber1963} (Propositions \ref{prop:quantum-glauber} and \ref{prop:classical-glauber}). Glauber dynamics on a C$^*$-algebra is considered in \cite{CarlenMaas2020} via a faithful representation, which always exists \cite{BR1}; we present here an intrinsic definition that does not require a representation. The main text uses this unified description only in the proof of Theorem \ref{thm:iso-on-S-invariants}.

\subsection{Glauber dynamics}
Let $\cA$ be a finite-dimensional C$^*$-algebra and let $H\in\cA$ be self-adjoint. For a completely positive (CP) map $\Phi:\mathcal{A}\to \mathcal{A}$ define
\begin{align}
    \Phi^{s,t}[x] := e^{isH}\Phi[e^{-isH}xe^{itH}]e^{-itH}, \qquad s,t\in \R,
\end{align}
and
\begin{align}\label{eqn:Phi-omega}
    \Phi^{\omega} := \lim_{T\to \infty}\frac{1}{4T^2}\int_{-T}^T\int_{-T}^Te^{i\omega(s-t)}\Phi^{s,t}\,ds\,dt,  \qquad \omega \in \R.
\end{align}
The limit exists because $\Phi^{s,t}$ is a finite sum of terms $e^{i(as+bt)}\Phi_{a,b}$ with $a,b$ in the set of differences of eigenvalues of $H$; it is nonzero for only finitely many $\omega$. Let $\Phi_1,\hdots, \Phi_M$ be CP maps on $\mathcal{A}$, and let $\gamma$ be a rate function satisfying $\gamma(\omega) = e^{-\beta\omega}\gamma(-\omega)$. Define the Glauber dynamics on $\mathcal{A}$ by the generator
\begin{align}\label{eqn:glauber-general}
    \mathcal{L}[x] = \sum_{\alpha=1}^M\sum_{\omega\in\R}\gamma(\omega)\left(\Phi^\omega_\alpha[x]- \frac{1}{2}\left\{x,\Phi^\omega_\alpha[\boldsymbol{1}]\right\} \right).
\end{align}
\begin{prop}\label{prop:quantum-glauber}
    Let $\mathcal{A} = \mathcal{B}(\mathcal{H})$ and let $\Phi_\alpha[x] = K_\alpha^\dagger xK_\alpha$ for $K_1,\hdots,K_M\in \mathcal{A}$. Then $\mathcal{L}$ coincides with the Davies generator (\ref{eqn:davies}) with jumps $K_\alpha$, where $K(\omega) := \sum_{E'-E=\omega}\Pi_{E'}K\,\Pi_E$ and $\Pi_E$ denotes the spectral projection of $H$ onto the eigenvalue $E$. In particular $\Phi_\alpha^\omega[x] = K_\alpha(\omega)^\dagger x K_\alpha(\omega)$, and $K_\alpha(\omega)$ raises the energy by $\omega$.
\end{prop}
\begin{proof}
    Since $K(\nu)$ maps the $E$-eigenspace of $H$ into the $(E+\nu)$-eigenspace, $e^{itH}K(\nu)e^{-itH} = e^{i\nu t}K(\nu)$. Writing $K = \sum_\nu K(\nu)$ and $K^\dagger = \sum_\nu K(\nu)^\dagger$ we get
    \begin{align}
        \Phi^{s,t}[x] = e^{isH}K^\dagger e^{-isH}\,x\,e^{itH}Ke^{-itH} = \sum_{\nu,\nu'}e^{-i\nu s}e^{i\nu't}K(\nu)^\dagger xK(\nu').
    \end{align}
    Multiplying by $e^{i\omega(s-t)}$ and averaging over $s,t\in[-T,T]$ as $T\to\infty$ kills every term except $\nu = \nu' = \omega$, so $\Phi^\omega[x] = K(\omega)^\dagger xK(\omega)$ and $\Phi^\omega[\boldsymbol{1}] = K(\omega)^\dagger K(\omega)$. Substituting into (\ref{eqn:glauber-general}) gives (\ref{eqn:davies}).
\end{proof}

\begin{prop}\label{prop:classical-glauber}
    Let $\mathcal{A} = C(\Omega)$ for a finite set $\Omega$, and suppose that $\Phi_\alpha[f] = f\circ\tau_\alpha^{-1}$, $\alpha = 1,\hdots,M$, for permutations $\tau_1,\hdots, \tau_M$ of $\Omega$, so that $\Phi_\alpha[\delta_\eta] = \delta_{\tau_\alpha(\eta)}$. Then
    \begin{align}
        (\mathcal{L}f)(\eta) = \sum_\alpha\gamma\big(H(\tau_\alpha^{-1}(\eta))-H(\eta)\big)\big(f(\tau_\alpha^{-1}(\eta)) - f(\eta)\big),
    \end{align}
    and $\Phi^\omega_\alpha[\boldsymbol 1]$ is the indicator function of $\{\eta: H(\tau_\alpha^{-1}(\eta))-H(\eta)=\omega\}$.
\end{prop}
\begin{proof}
    We compute the action on a basis element $\delta_\eta \in \mathcal{A}$ for $\eta \in \Omega$. We have
    \begin{align}
        \Phi_\alpha^{s,t}[\delta_\eta] = e^{i(s-t)\left(H(\tau_\alpha(\eta))-H(\eta)\right)}\delta_{\tau_\alpha(\eta)},
    \end{align}
    and so
    \begin{align}
        \Phi^\omega_{\alpha}[\delta_\eta] &= \lim_{T\to \infty}\frac{1}{4T^2}\int_{-T}^T\int_{-T}^Te^{i(s-t)(H(\tau_\alpha(\eta))-H(\eta)+\omega)}\delta_{\tau_\alpha(\eta)}\, ds\,dt \notag\\
        &= \left\{ \begin{array}{cc}
            \delta_{\tau_\alpha(\eta)} & \text{ if } H(\eta)-H(\tau_\alpha(\eta)) = \omega, \\
            0 & \text{ otherwise}.
        \end{array} \right.
    \end{align}
    On the other hand, $\Phi_\alpha^{s,t}[\boldsymbol{1}] = e^{i(s-t)(H - H\circ \tau_\alpha^{-1})}$, giving
    \begin{align}
        \Phi^\omega_{\alpha}[\boldsymbol{1}](\eta) = \left\{ \begin{array}{cc}
            1 & \text{ if } H(\tau_\alpha^{-1}(\eta))-H(\eta) = \omega, \\
            0 & \text{ otherwise}.
        \end{array} \right.
    \end{align}
    So
    \[
        \begin{aligned}
            \mathcal{L}[\delta_\eta] = \sum_\alpha \Big[&
            \gamma\big(H(\eta) - H(\tau_\alpha(\eta))\big)\delta_{\tau_\alpha(\eta)}\\
            &- \gamma\big(H(\tau_\alpha^{-1}(\eta)) - H(\eta)\big)\delta_{\eta}\Big],
        \end{aligned}
    \]
    which is the stated formula evaluated on $f=\delta_\eta$.
\end{proof}
In probabilistic terms, $\cL$ generates the continuous-time Markov chain on $\Omega$ that, from a configuration $\eta$, jumps to $\tau_\alpha^{-1}(\eta)$ at rate $\gamma\big(H(\tau_\alpha^{-1}(\eta)) - H(\eta)\big)$, so each move occurs at a rate determined by the energy change it causes. When $\Omega = C_2^{2n}$, $H=H_c$ and the $\tau_\alpha$ are the translations by $\bar P$, $P\in\cS$, which are involutions, this is the Glauber dynamics on Pauli errors (\ref{eqn:peme-explicit}).

For the rest of this appendix we fix a faithful trace $\tr$ on $\cA$, that is, a positive linear functional with $\tr(xy) = \tr(yx)$ for all $x,y\in\cA$ and $\tr(x^*x)>0$ for $x\neq 0$. For $\cA = \cB(\cH)$ we take the usual trace, and for $\cA = C(\Omega)$ summation over $\Omega$. In general the trace is a choice: a finite-dimensional C$^*$-algebra $\bigoplus_j M_{k_j}(\C)$ has one faithful trace for each choice of positive weights on the blocks. We let $\rho = e^{-\beta H}/Z$, $Z = \tr(e^{-\beta H})$, be the Gibbs state of $H$ with respect to this trace. The trace defines the inner product $(a,b)\mapsto\tr(a^*b)$ on $\cA$, and for a CP map $\Phi$ we let $\Phi^\dagger$ denote its adjoint with respect to this inner product, so that $\tr(\Phi[a]^*b) = \tr(a^*\Phi^\dagger[b])$ for all $a,b\in\cA$. Like $\rho$, the adjoint $\Phi^\dagger$ depends on the choice of trace.

\begin{prop}\label{prop:glauber-gns}
    Suppose the maps $\Phi_1,\hdots,\Phi_M$ are pairwise distinct and the set $\{\Phi_1,\hdots,\Phi_M\}$ is closed under adjoints (taken with respect to the inner product induced by $\tr$). Then $\cL$ is self-adjoint with respect to the inner product $\angles{x,y}_{GNS} := \tr(\rho x^* y)$.
\end{prop}
\begin{proof}
    For any $\alpha$, $s,t \in \R$ and $x,y\in \mathcal{A}$ we have, using that $\Phi_\alpha$ preserves adjoints and that $\rho$ commutes with $e^{itH}$,
    \begin{align}
        \tr(\rho \Phi_{\alpha}^{s,t}[x]^* y) &= \frac{1}{Z}\tr(\Phi_\alpha[e^{-itH}x^* e^{isH}]e^{-isH}ye^{itH-\beta H})\\
        &= \frac{1}{Z}\tr(e^{-itH}x^* e^{isH}\Phi_\alpha^\dagger[e^{-isH}ye^{itH-\beta H}])\\
        &= \tr(\rho x^*(\Phi_\alpha^\dagger)^{s,t+i\beta}[y]),
    \end{align}
    where $\Phi^{s,t}$ is defined for complex $t$ by the same formula. Since the inner product is antilinear in its first argument, the phase in the definition of $\Phi^\omega_\alpha$ is conjugated, and substituting $\tau = t+i\beta$ gives
    \begin{align}
        \tr(\rho \Phi_\alpha^\omega[x]^* y)&= \lim_{T\to \infty}\frac{1}{4T^2}\int_{-T}^T\int_{-T}^T e^{-i\omega(s-t)}\tr(\rho \Phi_{\alpha}^{s,t}[x]^* y) \,ds\,dt\\
        &= \lim_{T\to \infty}\frac{1}{4T^2}\int_{-T}^T\int_{-T}^T e^{-i\omega(s-t)}\tr(\rho x^*(\Phi_{\alpha}^\dagger)^{s,t+i\beta}[y])\, ds\,dt\\
        &= e^{\beta\omega}\lim_{T\to \infty}\frac{1}{4T^2}\int_{-T+i\beta}^{T+i\beta}\int_{-T}^T e^{i(-\omega)(s-\tau)}\tr(\rho x^*(\Phi_{\alpha}^\dagger)^{s,\tau}[y])\, ds\,d\tau\\
        &= e^{\beta\omega}\tr(\rho x^* (\Phi_\alpha^\dagger)^{-\omega}[y]).
    \end{align}
    The last line holds because the integrand is a finite sum of terms $c\,e^{i(as+b\tau)}$ with $a,b\in\R$, whose averages over the shifted segment $[-T,T]+i\beta$ have the same limit as over $[-T,T]$. Thus $\angles{\Phi_\alpha^\omega[x],y}_{GNS} = e^{\beta\omega}\angles{x,(\Phi_\alpha^\dagger)^{-\omega}[y]}_{GNS}$. Summing over $\alpha$ and $\omega$ and relabelling $\omega\to-\omega$, the adjoint of the jump part $\sum_{\alpha,\omega}\gamma(\omega)\Phi^\omega_\alpha$ is $\sum_{\alpha,\omega}e^{-\beta\omega}\gamma(-\omega)(\Phi_\alpha^\dagger)^{\omega} = \sum_{\alpha,\omega}\gamma(\omega)(\Phi_\alpha^\dagger)^{\omega}$ by the condition on $\gamma$, which equals the jump part since $\{\Phi_1,\hdots,\Phi_M\}$ is closed under adjoints.

    For the remaining term, $A := \sum_{\alpha,\omega}\gamma(\omega)\Phi^\omega_\alpha[\boldsymbol{1}]$ is self-adjoint, since $\Phi^{s,t}_\alpha[\boldsymbol{1}]^* = \Phi^{t,s}_\alpha[\boldsymbol{1}]$, and commutes with $\rho$, since $e^{iuH}\Phi^{s,t}_\alpha[\boldsymbol{1}]e^{-iuH} = \Phi^{s+u,t+u}_\alpha[\boldsymbol{1}]$ and the average defining $\Phi^\omega_\alpha$ is invariant under this shift. Hence $\angles{\{x,A\},y}_{GNS} = \angles{x,\{A,y\}}_{GNS}$, and $\cL$ is self-adjoint.
\end{proof}
For the Davies generator with Hermitian Pauli jumps, $\Phi_P[x] = PxP$ is self-adjoint, and for the Glauber dynamics on Pauli errors each $\Phi_{c,P}$ is a permutation by an involution, hence also self-adjoint; so Proposition~\ref{prop:glauber-gns} applies to both.

Let $G$ be a group acting on $\mathcal{A}$ by automorphisms $T_g$, $g\in G$, and write $\mathcal{A}^G := \{x\in \mathcal{A} : T_g(x) = x\ \forall g\}$. The following proposition is immediate from the definitions.
\begin{prop}\label{prop:glauber-covariance}
    Suppose that $H\in \mathcal{A}^G$ and that $T_g\circ \Phi_\alpha = \Phi_\alpha \circ T_g$ for each $\alpha$ and $g$. Then $\mathcal{L}\circ T_g = T_g \circ \mathcal{L}$. In particular, $\mathcal{L}$ preserves $\cA^G$.
\end{prop}

\section{The GNS Dirichlet form of Davies generators}\label{sec:gns-dirichlet-proof}
\begin{proof}[Proof of Lemma \ref{lem:gns-dirichlet}]
    Fix $P\in\cS$ and $\omega$, and write $V := P(\omega)$. Since $V$ maps the $E$-eigenspace of $H$ into the $(E+\omega)$-eigenspace, we have $\rho V = e^{-\beta\omega}V\rho$ and $\rho V^\dagger = e^{\beta\omega}V^\dagger\rho$, while $V^\dagger V$ and $VV^\dagger$ commute with $\rho$. Expanding $\|[V,A]\|_{GNS}^2 = \tr\big(\rho(A^\dagger V^\dagger - V^\dagger A^\dagger)(VA - AV)\big)$ and using these relations together with cyclicity of the trace gives
    \begin{align}
        \|[V,A]\|_{GNS}^2 = \tr(\rho A^\dagger V^\dagger VA) - \tr(\rho A^\dagger V^\dagger AV) - e^{\beta\omega}\tr(\rho A^\dagger VAV^\dagger) + e^{\beta\omega}\tr(\rho A^\dagger AVV^\dagger).
    \end{align}
    Multiplying by $\gamma(\omega)$ and using $e^{\beta\omega}\gamma(\omega) = \gamma(-\omega)$ (\ref{eqn:KMS}),
    \begin{align}\label{eqn:gns-dirichlet-term}
        \gamma(\omega)\|[V,A]\|_{GNS}^2 = {}&\gamma(\omega)\tr(\rho A^\dagger V^\dagger VA) - \gamma(\omega)\tr(\rho A^\dagger V^\dagger AV)\\
        &- \gamma(-\omega)\tr(\rho A^\dagger VAV^\dagger) + \gamma(-\omega)\tr(\rho A^\dagger AVV^\dagger).
    \end{align}
    The jump $P^\dagger\in\cS$ has $P^\dagger(-\omega) = V^\dagger$, and applying (\ref{eqn:gns-dirichlet-term}) to it (i.e.\ with $(V,\omega)$ replaced by $(V^\dagger,-\omega)$) and averaging the two identities gives
    \begin{align}
        \frac{1}{2}\left(\gamma(\omega)\|[V,A]\|_{GNS}^2 + \gamma(-\omega)\|[V^\dagger,A]\|_{GNS}^2\right) = -\angles{A,(\cL_{P,\omega} + \cL_{P^\dagger,-\omega})(A)},
    \end{align}
    where $\cL_{P,\omega}[A] := \gamma(\omega)\big(V^\dagger AV - \frac{1}{2}\{V^\dagger V,A\}\big)$ is the $(P,\omega)$ term of (\ref{eqn:davies}), and similarly for $\cL_{P^\dagger,-\omega}$. Since $(P,\omega)\mapsto(P^\dagger,-\omega)$ is an involution of the index set, summing over all $(P,\omega)$ counts each term of $\cL_q$ and each term of the claimed sum exactly twice, which proves the lemma.
\end{proof}

\end{document}